\documentclass{aa}

\usepackage{graphicx}
\usepackage{txfonts}
\usepackage{subcaption}
\usepackage{lscape}
\usepackage{placeins}
\usepackage[
    colorlinks=true,
    linkcolor=blue,
    citecolor=blue,
    urlcolor=blue
]{hyperref}

\newcommand{\sofiatwo}{\textsc{SoFiA}~2}

\defcitealias{Hess2015}{H15}
\defcitealias{NGC3281_ALMA_2023}{D23}

\begin{document}

\title{An environmental view of the galaxy NGC~3281}

\author{Vicente Salinas\inst{1}\corrauth{froemel@chalmers.se} 
\and Kelley M. Hess\inst{1,2}\email{kelley.hess@chalmers.se} 
\and Junhyun Baek\inst{3}\email{jhbaek1001@gmail.com} 
\and Clara C. de la Casa\inst{4,5}\email{claracd726@gmail.com} 
\and Ralf Kotulla\inst{6}\email{kotulla@wisc.edu} 
\and S. S. Sridhar\inst{7}\email{sarrvesh.ss@gmail.com} 
\and Hao Chen\inst{8}\email{HaoChen.cluster@gmail.com} 
\and Aeree Chung\inst{9}\email{achung@yonsei.ac.kr} 
\and Kana Morokuma\inst{10}\email{kanamoro@ioa.s.u-tokyo.ac.jp} 
\and Valeria Olivares\inst{11}\email{valeria.olivares@usach.cl} 
\and Yuanyuan Su\inst{12}\email{ysu262@g.uky.edu} 
\and Ming Sun\inst{13}\email{ms0071@uah.edu}
}

\institute{Department of Physics and Astronomy, Chalmers University of Technology, Onsala Space Observatory, SE-439 92 Onsala, Sweden
\and ASTRON, the Netherlands Institute for Radio Astronomy, Postbus 2, 7990 AA, Dwingeloo, The Netherlands
\and Korea Astronomy and Space Science Institute, 776 Daedeok-daero, Yuseong-gu, Daejeon 34055, Republic of Korea
\and Instituto de Astrofísica de Andalucía (CSIC), Glorieta de la Astronomía s/n, 18008 Granada, Spain
\and European Southern Observatory, Alonso de Córdova 3107, Vitacura, Santiago, Chile
\and Department of Astronomy, University of Wisconsin-Madison, 475 N Charter St, Madison, WI 53706, USA
\and SKA Observatory, Jodrell Bank, Lower Withington, Macclesfield, SK11 9FT, United Kingdom
\and Research Center for Computational Earth and Space Science, Zhejiang Laboratory, Hangzhou 311121, China
\and Department of Astronomy, Yonsei University, 50 Yonsei-ro, Seodaemun-gu, Seoul 03722, Republic of Korea
\and Institute of Astronomy, Graduate School of Science, The University of Tokyo, 2-21-1 Osawa, Mitaka, Tokyo 181-0015, Japan
\and Departamento de Física, Universidad de Santiago de Chile, Av. Victor Jara 3659, Santiago 9170124, Chile
\and Department of Physics and Astronomy, University of Kentucky, 505 Rose Street, Lexington, KY 40506, USA
\and Department of Physics \& Astronomy, University of Alabama in Huntsville, 301 Sparkman Dr NW, Huntsville, AL 35899, USA}

\date{Received XXX / Accepted XXX}

\abstract{Neutral atomic hydrogen (\ion{H}{i}) provides the gas reservoir that fuels star formation. Environmental mechanisms in galaxy clusters alter the fate of this gas, thereby influencing galaxy evolution. These mechanisms range from gravitational interactions to hydrodynamical effects, which can ignite or enhance internal processes such as AGN activity. The current picture of cluster galaxy evolution is thus shaped by a complex interplay of these factors. We present an environmental study of the Seyfert~2 galaxy NGC~3281 in the Antlia cluster using deep MeerKAT \ion{H}{i} and radio continuum observations, complemented by deep optical DECam imaging. NGC~3281 hosts a truncated \ion{H}{i} disk and is missing $\sim81^{+12}_{-28}\%$ of its expected \ion{H}{i} mass. We report the discovery of an isolated, large \ion{H}{i} cloud extending up to $\sim200$~kpc from NGC~3281 while carrying the kinematic signature of the galaxy’s rotation. Together with two smaller nearby \ion{H}{i} clouds, this material accounts for $\sim18^{+26}_{-10}\%$ of the inferred missing \ion{H}{i}. The \ion{H}{i} morphology and distribution indicate RPS as the dominant mechanism shaping the gas, while the complete detachment of the cloud and faint stellar features suggest that a past weak gravitational interaction contributed to loosening the gas reservoir. We estimate that the main \ion{H}{i} cloud was stripped from the galaxy $\sim300$~Myr ago. We detect strong redshifted \ion{H}{i} absorption consistent with ongoing cold gas inflow, and the radio continuum emission reveals kpc-scale bipolar outflows emerging from the nucleus. NGC~3281, therefore, represents one of the clearest nearby examples of a galaxy undergoing multiple simultaneous evolutionary processes.}

\keywords{
Galaxies: clusters: individual: Antlia --
Galaxies: individual: NGC~3281 --
Galaxies: clusters: intracluster medium --
Galaxies: interactions --
Galaxies: active --
Galaxies: evolution
}

\maketitle
\nolinenumbers

\section{Introduction}
\label{sec:introduction}

It has been well established that the evolution of galaxies is greatly impacted by their environment \citep[e.g.][]{Davies&Lewis1973,
Dressler1980,
Kennicutt1983,
Giovanelli&Haynes1985,
Whitmore1993, 
Solanes2001,
Baldry2006,
Gavazzi2010,
Peng2010}. As the densest large-scale structures in the universe, galaxy clusters host the most extreme conditions for galaxy evolution. They serve as nodes in the cosmic web, where hundreds to thousands of galaxies converge, leading to gravitational interactions with other galaxies and the cluster potential, as well as effects driven by the interaction between the hot intracluster medium (ICM) and the interstellar medium (ISM). While these processes can temporarily enhance star formation \citep[e.g.][]{Kennicutt1987,Gavazzi1995,delaCasa2025}, the end result that we observe is that galaxies in clusters experience a halt of their star formation compared to isolated galaxies of similar mass in the field \citep{Boselli2014,Jaffe2016}. 

Physical mechanisms driving galaxy evolution are often divided into two broad categories: internal and external factors. On the one hand, internal processes occur within the galaxy itself, such as gravitational instabilities, active galactic nuclei (AGN) feedback, or supernova feedback. On the other hand, external factors are caused by the interaction between a galaxy and its environment, and become increasingly more prominent in denser environments. These are further classified into gravitational effects, such as mergers, tidal interactions, and harassment \citep{Spitzer&Baade1951,Merritt1983,Moore1998}, and hydrodynamical effects, including ram pressure stripping (RPS), thermal evaporation and viscous stripping \citep{Gun&Gott1972,Cowie&Songalia1977,Nulsen1982}.

Among the internal processes, AGN have been found to play an important role in a galaxy's evolution \citep{Fabian2012}. These are powered by the accretion of material onto a supermassive black hole (SMBH), located at the center of galaxies \citep{Rees1984,Kormendy2013}. As a consequence of the accretion process, large amounts of energy are released outward into the ISM and the ICM \citep{Silk&Rees1998}, often observable in the form of radio continuum outflows and jets \citep[e.g.][]{Blandford&Rees1974}. These can disturb the cold gas reservoir (primarily neutral atomic hydrogen, with temperatures typically below $10^4$~K; \citealt{Saintonge&Catinella2022}) in a galaxy by heating or pushing the gas, thereby lowering the efficiency of star formation \citep{Harrison2017,Fiore2017,Nesvadba2021}. 

In this context, neutral atomic hydrogen (\ion{H}{i}) provides a key tracer for studying how the cold gas reservoir in a galaxy is affected. In AGN host galaxies, \ion{H}{i} outflows can be detected as blueshifted absorption against an underlying continuum \citep{Morganti1998}, while redshifted \ion{H}{i} absorption can be a sign of inflow \citep[e.g.][]{Maccagni2017}. More generally, \ion{H}{i} emission provides a large scale view of the remaining cold gas distribution in a galaxy. As the least bound component of the ISM, \ion{H}{i} can be easily stripped by gravitational interactions or RPS, making it highly sensitive to environmental effects.

Gravitational interactions between galaxies or with the cluster potential can alter multiple components in a galaxy, including both the stellar and gaseous components. This can completely change the morphology of a galaxy, often producing asymmetric features such as tidal tails, bridges, or disturbed gas kinematics \citep{ToomreToomre1972,Hibbard&vanGorkom1996,Reynolds2020,Hank2025}. In contrast, RPS primarily affects the gaseous component, typically producing one-sided features and an outside-in truncation (i.e. a reduction in the radial extent of the gas disk) \citep{Warmels1988,Cayatte1990,Chung2009,Hess2022}.

In the current picture of galaxy evolution in clusters (see \citealt{Boselli&Gavazzi2006,Cortese2021} for a review), all these mechanisms rarely act independently. Rather, what we observe is a combination of multiple effects happening simultaneously and potentially altering the effectiveness of each individual process. For instance, simulations by \cite{Mayer2006} show how tidal forces can weaken the gravitational potential, causing  the gas in a galaxy to be more easily stripped by RPS. Tidal interactions and RPS are frequently expected to occur together in dense environments, which can make their combined signatures difficult to disentangle. This challenge is addressed with simulated samples in \cite{Smith2025}, who demonstrate that their diagnostic becomes even more sensitive to detecting RPS when it occurs simultaneously with tidal interactions. 

Many observational examples of gravitational and hydrodynamical processes acting together have also been found, such as in the Virgo cluster \citep{Oosterloo2005} and in the Fornax cluster \citep{Kleiner2021,Serra2023,Serra2024}. These examples often show a clear one sided \ion{H}{i} tail or extended \ion{H}{i} cloud, together with signatures of a gravitational interaction, such as disturbed old stellar features or unusual velocity gradients. In \cite{Serra2023} they argue that tidal forces were a necessary step for RPS to be able to further displace the \ion{H}{i}, given the relatively weak ram pressure in the Fornax cluster.

With the new generation of radio interferometers, sensitive \ion{H}{i} observations are revealing increasingly low column density gas in clusters without an obvious optical counterpart \citep[e.g.][]{Koopmann2008,Serra2013,Hess2015,Kleiner2021,Jozsa2022}. Such ``clouds'' of \ion{H}{i} are often interpreted as the result of gas stripped from nearby galaxies. Recent simulations by \cite{Chaturvedi2024} tailored to MeerKAT \citep{Jonas2016} sensitivities in Fornax-like clusters show a significant population of low column density \ion{H}{i} clouds extending hundreds of kiloparsecs ($\sim350$ kpc on average) from the cluster galaxies into the ICM. Their study suggests these clouds are associated with stripped gas from satellite galaxies. However, the survival timescales of these clouds within the ICM remain uncertain, and could provide useful constraints on the physical processes governing gas stripping in cluster environments.

Another not fully understood connection is the extent to which environmental effects can influence nuclear activity. Conflicting results have been reported in the literature, with some claiming that the fraction of AGN in cluster galaxies is lower than that of the field \citep[e.g.][] {Dressler1985,Haines2012,Lopes2017}, while others claim the fractions are comparable \citep[e.g.][]{Martini2007,vonderLinden2010}. Tidal interactions are known to efficiently drive inflows of gas toward the SMBH, and are therefore a well-established mechanism for triggering AGN activity \citep[e.g.][]{Shlosman1989,Byrd1990,DiMatteo2005,Hopkins&Quataert2010,Avirett-Mackenzie2024,PauloV2025}. In this regard, galaxy-galaxy interactions would be more common in smaller groups rather than big galaxy clusters since merger rates are suppressed in high velocity dispersion environments \citep{Ostriker1980,Makino&Hut1997}. As a consequence, AGN activity may be preferentially associated with pre-processed galaxies in group environments prior to accretion into the cluster. 

In contrast, the impact of RPS on nuclear activity remains more uncertain. While RPS can remove the gas that could feed the AGN, some studies suggest it may briefly enhance accretion during the peak of the stripping process \citep{Poggianti2017,Peluso2022}. According to \cite{Gun&Gott1972} formalism, RPS is more efficient when a galaxy moves fast and through a dense medium. Phase-space diagrams have shown these conditions occur preferentially for recently infalling galaxies \citep{Rhee2017,Jaffe2018}. Consistent with this picture, it has been shown that AGN in clusters are most likely to be found in the infalling region, rather than the virialized core \citep{Haines2012,Maier2022}. 

To shed light on some of these questions and explore these processes in detail, we focus on the nearby Antlia galaxy cluster. Antlia provides an environment to study galaxies in a dynamically
young, low-mass, and unrelaxed cluster with a virial radius of $\sim887$~kpc \citep{Wong2016}. It is located south-west of the Hydra cluster and is connected
to it by a large scale structure filament. The cluster is composed of two groups centered on NGC~3258 and
NGC~3268 that are in the process of merging along the same direction as the filament linking Antlia and Hydra, making Antlia a compelling system for studying infalling galaxies
in the early stages of cluster assembly \citep{Castelli2008}. Its proximity further enables detailed, well-resolved studies of the \ion{H}{i} distribution in galaxies and their surroundings.

The dynamical state of the cluster is reflected in the properties of its ICM. Unlike relaxed cool-core clusters, Antlia exhibits a relatively uniform X-ray surface brightness distribution in its central regions, lacking the strong central peak characteristic of cool-core systems \citep{Nakazawa2000,Wong2016}. In such an environment, both hydrodynamical and gravitational processes are favored and can strongly influence the cold gas component of galaxies. These processes may not only remove or redistribute gas, but also influence its transport toward the central regions of galaxies. Furthermore, \cite{Hu2023} find enhanced AGN activity in Antlia compared to more relaxed nearby clusters such as Virgo and Fornax, consistent with its dynamically young and merging state. 

The \ion{H}{i} study by \citet{Hess2015} (hereafter H15) shows that gas-rich galaxies in Antlia preferentially
avoid the central region, with \ion{H}{i} detections predominantly found at larger cluster-centric radii,
based on the sensitivity limits of the available KAT-7 observations at the time.
The MeerKAT
observations used in this work, with substantially improved sensitivity and angular resolution,
are part of a broader effort aimed at characterizing the
\ion{H}{i} properties of galaxies and \ion{H}{i} gas throughout the Antlia cluster, which will be
presented in future studies. 

In this paper, we focus specifically on the environmentally
affected spiral galaxy NGC~3281 and its immediate surroundings, using this system as a detailed case
study to investigate the interplay between environmental effects and nuclear activity. NGC~3281 is a well-known Seyfert~2 galaxy \citep{Phillips1983,Storchi-Bergmann1992} and hosts extended radio continuum emission \citep{Liu2025}. This makes it a particularly suitable target for studies of neutral gas in absorption and emission. The previous \ion{H}{i}
observations by \citetalias{Hess2015} revealed both absorption against the central radio continuum and a nearby extended \ion{H}{i}
structure, motivating the detailed MeerKAT investigation of NGC~3281 and its
surroundings presented in this work.

NGC~3281 is an early-type spiral galaxy of morphological type Sab (see Table~\ref{tab:ngc3281_properties} for basic properties of the system). With a stellar mass of order $M_* \sim 10^{9.5}\,M_\odot$ \citepalias{Hess2015}, it is a moderately massive disk galaxy. It is located at a projected distance of $\sim 420$~kpc north-east of the center of the Antlia cluster, roughly at half its virial radius, along the same direction as the filament connecting Antlia to the Hydra cluster and the merging axis of the two Antlia subgroups. Its projected location within the Antlia cluster therefore makes NGC~3281 a plausible candidate for a recently infalling galaxy.

\begin{table}
    \caption{Basic properties of NGC~3281.}
    \label{tab:ngc3281_properties}
    \centering
    \begin{tabular}{ll}
        \hline\hline
        Parameter & Value \\
        \hline
        Morphology & Sab (Seyfert~2)\tablefootmark{a,b} \\
        R.A. (J2000) & $10^{\rm h}31^{\rm m}52.09^{\rm s}$ \\
        Dec. (J2000) & $-34^\circ51'13.4''$ \\
        Inclination & $64^\circ$\tablefootmark{c} \\
        Stellar mass & $\log_{10}(M_*/M_\odot)=9.6$\tablefootmark{d} \\
        Systemic velocity & $3381~{\rm km\,s^{-1}}$ (BARY, optical)\tablefootmark{e} \\
        \hline
    \end{tabular}
    \tablefoot{
        \tablefoottext{a}{\citet{Winter2009}.}
        \tablefoottext{b}{\citet{Phillips1983}.}
        \tablefoottext{c}{\citet{Storchi-Bergmann1992}.}
        \tablefoottext{d}{\citepalias{Hess2015}.}
        \tablefoottext{e}{\citet{NGC3281_ALMA_2023}, converted from the LSRK radio convention to the barycentric optical convention.}
    }
\end{table}

NGC~3281 has been extensively studied in the context of its AGN, most notably by
\citet{Storchi-Bergmann1992}, who identified a heavily obscured Seyfert~2 nucleus and a prominent biconical ionization structure extending on kiloparsec scales. Subsequent infrared and X-ray studies have shown that the nucleus of NGC~3281 is extremely obscured, with column densities in the
Compton-thick regime and one of the deepest silicate absorption features observed among Seyfert galaxies, consistent with the presence of a compact dusty torus \citep{Sales2011}. Recent ALMA CO(2--1) observations by \citet{NGC3281_ALMA_2023} (hereafter \citetalias{NGC3281_ALMA_2023}) have
revealed the presence of cold molecular gas outflows encasing the ionized biconical structure,
highlighting the multi-phase nature of AGN-driven outflows in NGC~3281.

Despite this extensive work on the nuclear properties of NGC~3281, the galactic disk and its environmental evolution within the Antlia cluster have received little attention. In particular, the connection between its AGN outflows and the large-scale distribution of neutral gas in its surroundings remains unexplored. \citetalias{Hess2015} reported an \ion{H}{i} detection in the vicinity of NGC~3281, listed as source 8 in their Table 2, that could not be associated with an obvious optical counterpart. The source was assumed to be unresolved in the KAT-7 observations, although in hindsight it appears marginally resolved. \citetalias{NGC3281_ALMA_2023} noted optical features
suggestive of a past gravitational perturbation. Despite these indications, the origin of the surrounding neutral gas could not be assessed with previous data. With this study, we combine deep MeerKAT \ion{H}{i} and radio continuum observations with DECam optical imaging to investigate the neutral gas environment of NGC~3281 and assess the role of environmental processes in shaping its present-day state and their connection to its AGN activity.

Throughout this paper we assume a $\Lambda$CDM cosmology with a Hubble constant $H_{0}=70\ \mathrm{km\ s^{-1}\ Mpc^{-1}}$, present matter density $\Omega_{m}=0.3$, and dark energy density $\Omega_{\Lambda}=0.7$. We adopt a cluster redshift of $z=0.00933$, corresponding to a heliocentric velocity of $v_{\mathrm{hel}}=2797\ \mathrm{km\ s^{-1}}$ \citep{Castelli2008}. The corresponding distance is taken to be $D = 39.9\ \mathrm{Mpc}$, consistent with the assumed cosmology and previous estimates \citep{Wong2016}. This distance is adopted for NGC~3281 and all nearby sources associated with the Antlia cluster. At this distance, $1''$ corresponds to $0.193\ \mathrm{kpc}$ ($11.6\ \mathrm{kpc\ arcmin^{-1}}$). We adopt NGC~3268 as the Antlia cluster center, with coordinates $\alpha_{\rm J2000}=10^{\rm h}30^{\rm m}00.72^{\rm s}$ and $\delta_{\rm J2000}=-35^\circ19'30.0''$ from \citet{Cantiello2005}. Unless explicitly stated otherwise, all velocities presented throughout this paper use the optical velocity convention and are given in the barycentric reference frame.

\section{Data and sample}

\subsection{MeerKAT Observations}

\begin{figure}[ht!]
    \centering
    \includegraphics[width=0.48\textwidth]{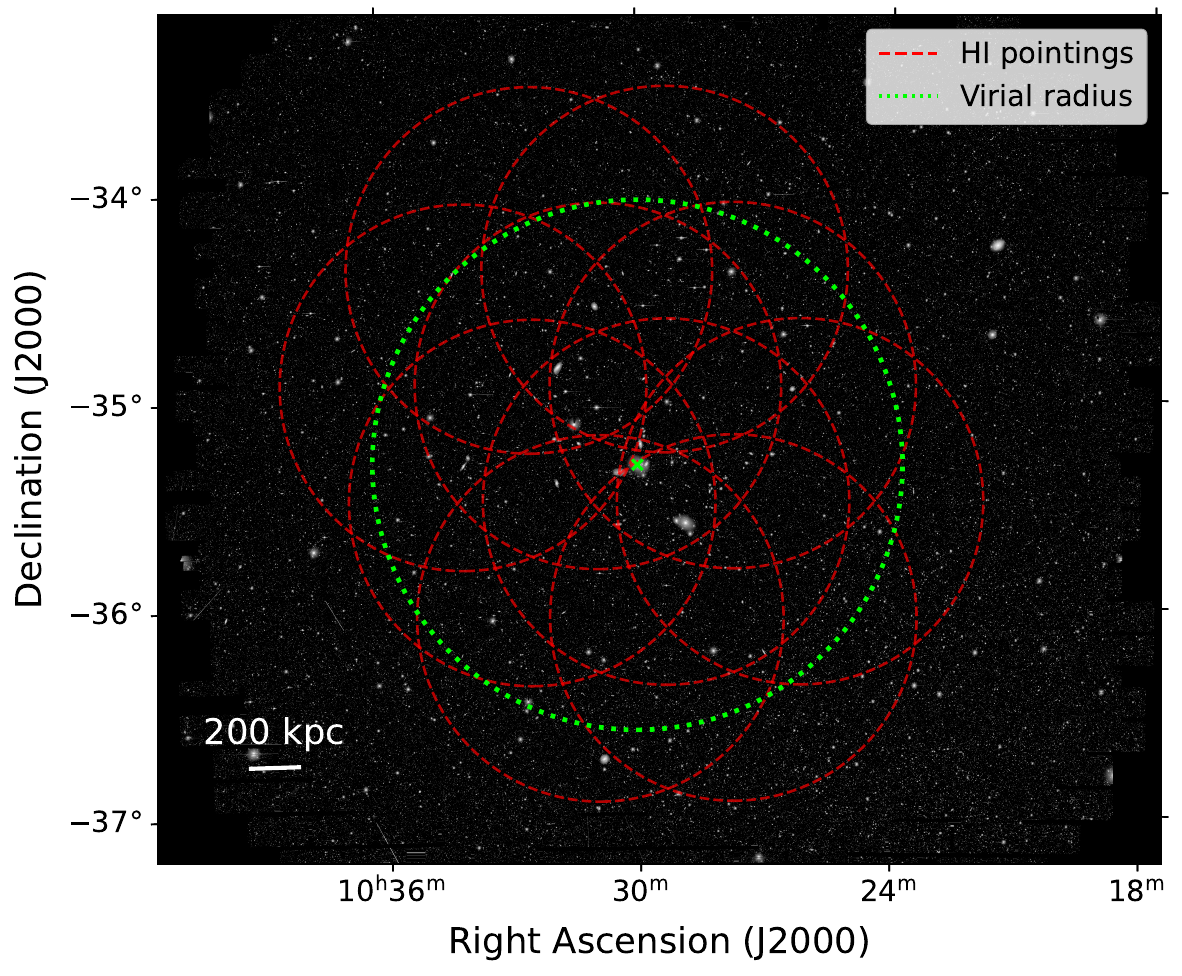}
    \caption{Optical DECam image of the Antlia cluster in the r-band, overlaid with the MeerKAT coverage. Red dashed circles indicate the edges of the $10$ pointings down to the 10\% sensitivity level. The green dotted circle represents the virial radius ($R_{200}=887\ \mathrm{kpc}$; \citealt{Wong2016}), centered on the adopted Antlia cluster center defined by NGC~3268 \citep{Cantiello2005}, which is marked by the green cross.}
    \label{fig:Pointings}
\end{figure}

We observed NGC~3281 and the surrounding environment as part of a 10-pointing mosaic of the Antlia cluster with an effective footprint of $8.75~\mathrm{deg}^2$, obtained with the MeerKAT Telescope (SCI-20210212-KH-01, PI: K.~Hess). These observations represent the deepest \ion{H}{i} and radio continuum observations of the Antlia cluster to date, covering the full cluster virial radius ($887$~kpc; \citealt{Wong2016}) and extending beyond it by approximately $1.2$--$1.4$ times the virial radius along the direction of the Hydra--Antlia filament. The mosaic was observed in 32K mode over eight sessions. The 10 overlapping pointings are shown in Fig.~\ref{fig:Pointings}. The MeerKAT L-band receivers cover a frequency range of 856 MHz with an RF bandwidth between approximately 900--1670 MHz. In wideband fine (32K) mode, the data are divided into 32,768 channels with a channel width of 26.123 kHz \citep{vanderByl2022}.

In order to maintain the same UV coverage and subsequent PSF across the mosaic, we cycled between the $10$ mosaic pointings, interspersed with regular visits to the gain calibrator. Each mosaic pointing was observed for $\sim240$ seconds, the gain calibrators were observed $\sim40$ minutes apart, and the mosaic pointings were visited $8$ times per session. We observed a flux/bandpass and a polarization calibrator at the beginning, middle, and end of each session for a total of ~6h20m per observing session.  In total, each mosaic pointing had just under 4.5 hours of on-source time before calibration and flagging.  

The spectral line and the radio continuum data products were produced following different calibration schemes as described in sections~\ref{sec:hi_analysis} and \ref{sec:rc_analysis}, respectively.

\subsection{Spectral line data reduction} \label{sec:hi_analysis}

Before spectral line calibration, we split off the frequency range $1390.00$--$1417.95\ \mathrm{MHz}$. These data from each observing session were subsequently calibrated using the \texttt{CARACal} pipeline\footnote{\url{https://github.com/caracal-pipeline/caracal}} \citep{Jozsa2020} on the \texttt{ilifu} computer cluster hosted at the Inter-University Institute for Data Intensive Astronomy (IDIA)\footnote{\url{https://www.idia.ac.za/}}, using standard procedures.   

For the spectral line imaging and \ion{H}{i} source finding, we followed a similar strategy to what has been developed by the Fornax Cluster Survey \citep{Serra2023} and MHONGOOSE surveys \citep{deBlok2024}: we imaged the cluster at the lowest spatial resolution first, performed source finding to create a clean mask, cleaned the data, and performed source finding again to create a "final mask". This final mask was then used as the starting point for cleaning the next-highest-resolution image. The source finding was performed using the \textsc{SoFiA}-2 software \citep{SoFiA2015,Westmeier2021}, and the cleaning was carried out in the image plane using the Apercal \citep{Adebahr2022} implementation of Miriad \citep{Sault2011}, parallelized by channel, to clean in the image plane\footnote{adapted from \url{https://github.com/kmhess/aper_sf2}}.

\begin{table}[ht!]
    \caption{\ion{H}{i} data cube properties for the four imaging setups.}
    \label{tab:hi_setups}
    \centering
    \begingroup
    \setlength{\tabcolsep}{4pt}
    \begin{tabular}{@{}lccccc@{}}
        \hline\hline
        name & robust & taper & resolution & noise & $N_{\mathrm{H\,I},3\sigma}$ \\
             &        & (k$\lambda$) & (arcsec) & (Jy\,beam$^{-1}$) & (cm$^{-2}$) \\
        \hline
        $70^{\prime\prime}$ & 0.5 & 60 & $71.1'' \times 69.3''$ & $3.5\times10^{-4}$ & $5.3\times10^{18}$ \\
        $48^{\prime\prime}$ & 0.5 & 30 & $49.7'' \times 46.1''$ & $2.8\times10^{-4}$ & $8.2\times10^{18}$ \\
        $30^{\prime\prime}$ & 0.0 & 15 & $34.4'' \times 26.2''$ & $2.7\times10^{-4}$ & $2.1\times10^{19}$ \\
        $16^{\prime\prime}$ & 0.0 & 6  & $20.5'' \times 12.1''$ & $2.2\times10^{-4}$ & $6.6\times10^{19}$ \\
        \hline
    \end{tabular}
    \endgroup
    \tablefoot{The name given to each cube corresponds to the average of the major and minor axes of the synthesized beam. Listed are the Briggs robustness parameter and applied uv-taper. The resulting resolution is given as the synthesized beam size. The rms noise per channel was computed from a background region. The column density was evaluated at a level of $3\sigma_{\mathrm{NGC3281}}\Delta v$, where $\sigma_{\text{NGC~3281}}$ is the level of RMS noise around the mask of NGC~3281 at the respective resolution, calculated by \sofiatwo, and we adopt $\Delta v = 20~\mathrm{km\,s^{-1}}$.}
\end{table}

At each resolution, the \ion{H}{i} cubes for each pointing, per session, were imaged separately from the original UV data, and images from each session of a given pointing were then co-added (as were the PSFs).  The co-added pointings were then mosaicked using the mosaicking software package MosaicQueen\footnote{\url{https://github.com/caracal-pipeline/MosaicQueen}} to create the full 2.8 deg x 3.6 deg mosaic. Upon inspecting the lowest resolution mosaic data we identified two main issues affecting the initial source finding. First, a number of bright \ion{H}{i} sources in the field exhibited strong sidelobes. Second, the continuum subtraction performed during the UVLIN step in \texttt{CARACal} was imperfect in the vicinity of bright sources, resulting in negative bowls that biased the initial source finding. Residual continuum was removed prior to cleaning by iteratively fitting and subtracting a natural cubic spline baseline along the spectral axis at each spatial pixel. To mitigate the sidelobe contamination, we first performed a shallow clean on the individual co-added pointings using a $3\sigma$ threshold and restricted to the source mask, effectively removing the worst sidelobes, before re-mosaicking them to perform a more complete source finding. Using the resulting initial mask for the full mosaic, the mask was regridded back to the individual pointings and used to guide a subsequent deeper, mask-constrained clean down to a $0.5\sigma$ threshold. For the higher-resolution images, the cubic spline continuum subtraction was repeated, but an additional shallow clean was not required, as the cleaning was guided by the mask obtained at the previous resolution.

For the lowest resolution we ran the \texttt{CARACal} imaging step with a robust and taper parameter of $r=0.5$ and $k\lambda=60$, respectively. This provided an average resolution of $70^{\prime\prime}$. Then, for the following resolutions we utilized $(r=0.5,k\lambda=30$), $(r=0,k\lambda=15)$, and $(r=0,k\lambda=6)$, yielding average resolutions of $48^{\prime\prime}$, $30^{\prime\prime}$, and $16^{\prime\prime}$, respectively. Throughout this paper, we will refer to the images at different resolutions by these average values. Table \ref{tab:hi_setups} provides a summary of our imaging parameters and statistics.

\subsection{Radio continuum data reduction} \label{sec:rc_analysis}

Unlike the spectral line data analysis discussed in the previous section, the radio continuum data reduction included visibility data from the entire observing bandwidth from 900~--~1670~MHz. The raw 32K fine-channelized visibility data were first averaged to the equivalent of visibility data produced by the 4K correlator mode before proceeding with calibration and imaging. 

We calibrated and imaged our visibility data following standard procedures using the Common Astronomy Software Application \citep[CASA version 6.4;][]{casa2022} and \texttt{WSClean} \citep[version 3.1;][]{offringa-wsclean-2014,offringa-wsclean-2017} software packages. The calibration and imaging strategy implemented in our pipeline is functionally similar to other publicly available MeerKAT pipelines like the \texttt{IDIA} pipeline\footnote{\url{https://github.com/idia-astro/pipelines}} and the \texttt{CARACal} pipeline. The calibration applied to each target, based on gain solutions derived from the calibrator scans, was further refined through several iterations of phase-only self-calibration and a final phase-and-amplitude self-calibration iteration. 

We imaged each target pointing separately using \texttt{WSClean}. The calibrated visibilities were Fourier-transformed using the fast W-gridder algorithm \citep{arras2021,Ye2022} with a Briggs visibility weighting scheme \citep{briggs1995}, resulting in a final angular resolution of $7^{\prime\prime}$. The images from the individual pointings were combined using a linear mosaicking strategy, taking the MeerKAT primary beam into account. The radio continuum emission from NGC~3281 is discussed in section~\ref{sec:rc_results} below. The full radio continuum mosaic will be presented in a future publication.

\subsection{Optical imaging}

In addition to the MeerKAT observations, we make use of deep optical imaging of the Antlia cluster obtained with the Dark Energy Camera (DECam; \citealt{Flaugher2015}) in the $u$, $g$, and $r$ bands. These images provide the highest quality optical view of NGC~3281 to date and are used throughout this work as a reference for the stellar morphology and surrounding environment. Three-color optical composite images were constructed using the DECam $r$, $g$, and $u$ bands, mapped to red, green, and blue, respectively. The $r$- and $g$-band emission primarily traces the evolved stellar population and large-scale stellar structure, while the $u$ band is more sensitive to younger stellar populations and regions of recent star formation.

The DECam imaging was reduced using a bespoke pipeline, described in \citealt{Hess2022,delaCasa2025}, following standard procedures including bias subtraction, flat-fielding, astrometric calibration, background subtraction, and construction of the final mosaics. A full description of the observations, data reduction, and imaging depth will be presented in a forthcoming publication.

\section{Results}

\begin{figure*}[t!]
  \centering

  \begin{subfigure}[b]{0.48\textwidth}
    \includegraphics[width=\textwidth]{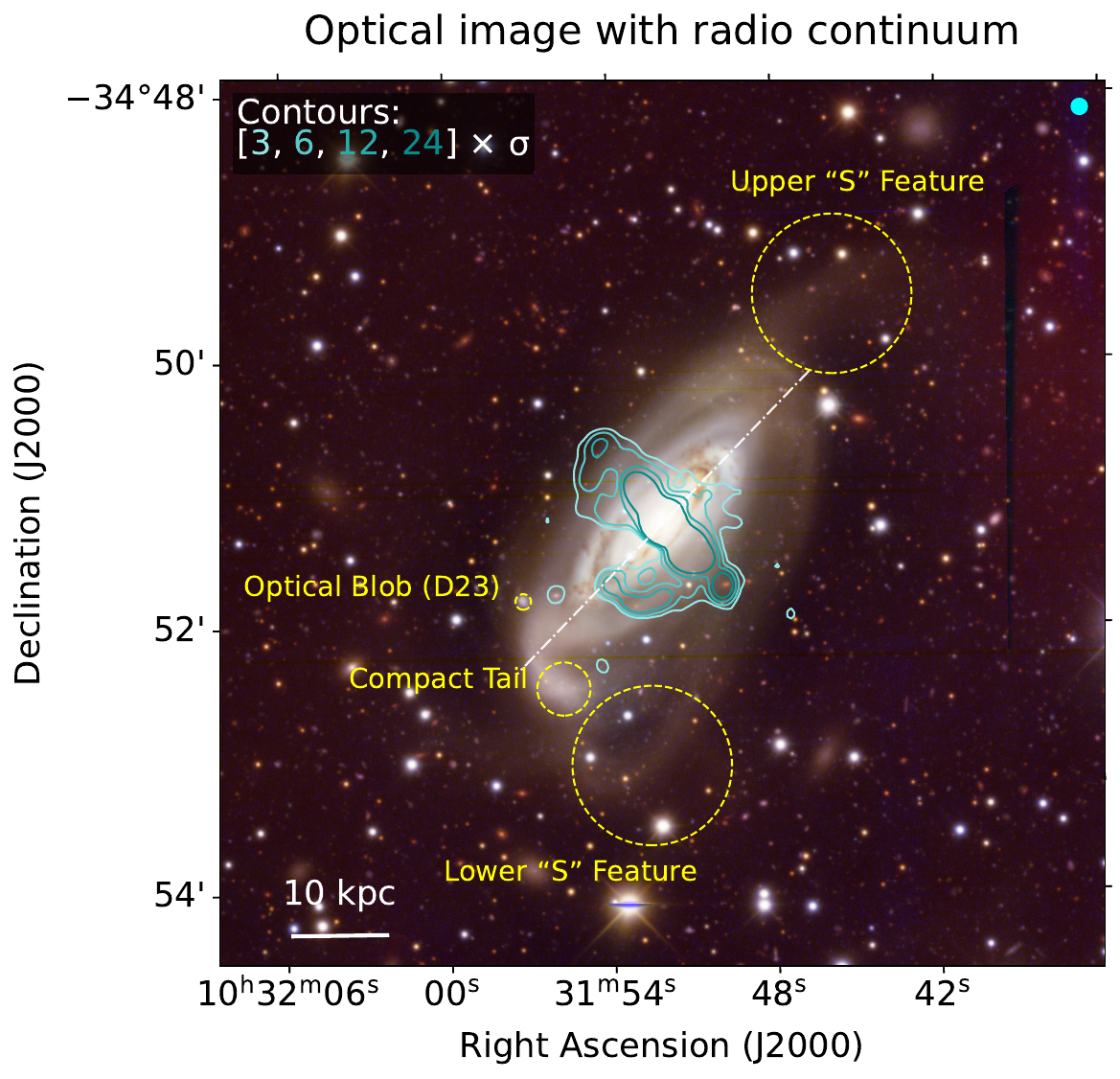}
  \end{subfigure}
  \hfill
  \begin{subfigure}[b]{0.48\textwidth}
    \includegraphics[width=\textwidth]{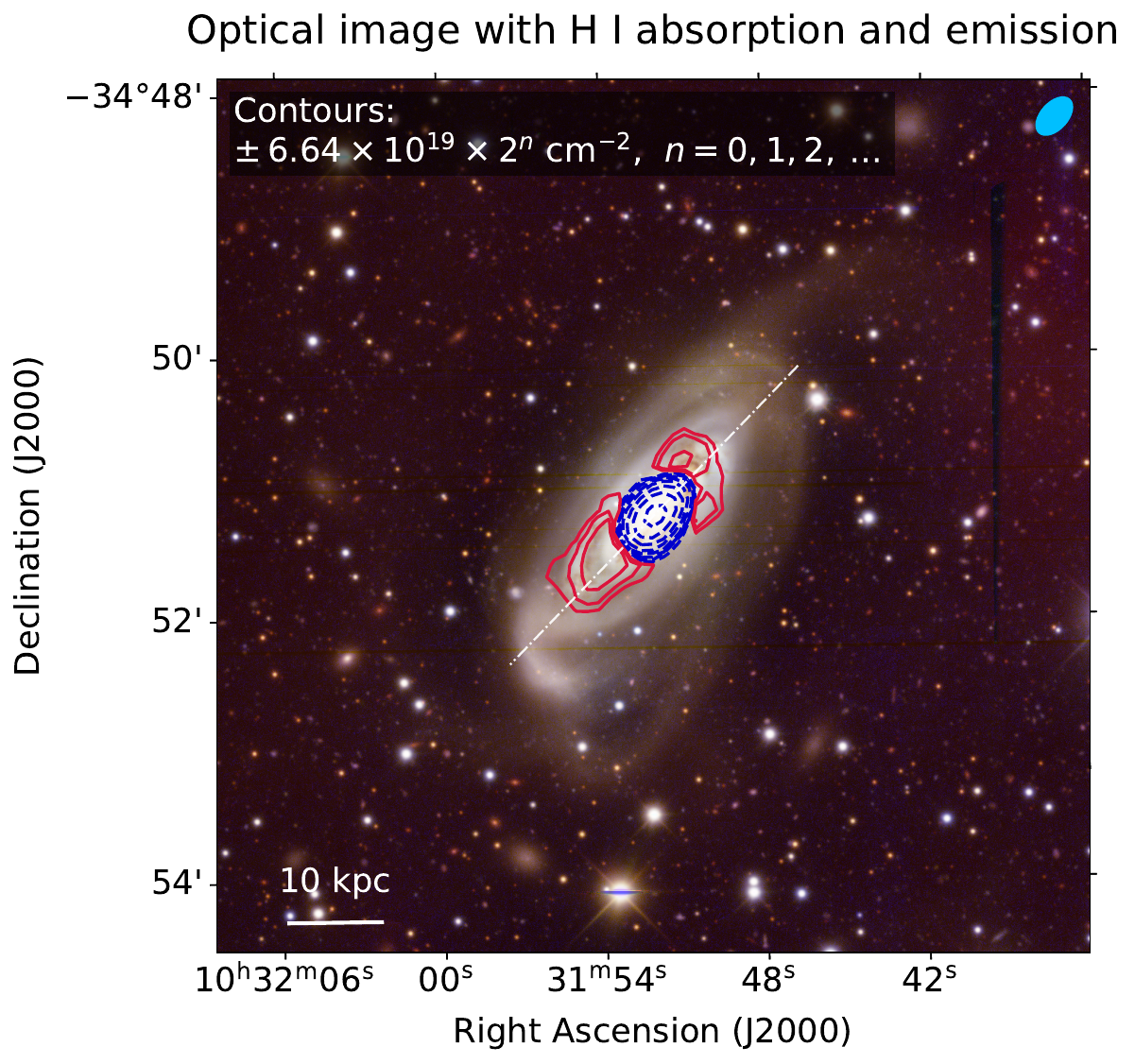}
  \end{subfigure}

  \vspace{1em}

  \begin{subfigure}[b]{0.48\textwidth}
    \raisebox{1.8em}{
      \includegraphics[width=\textwidth]{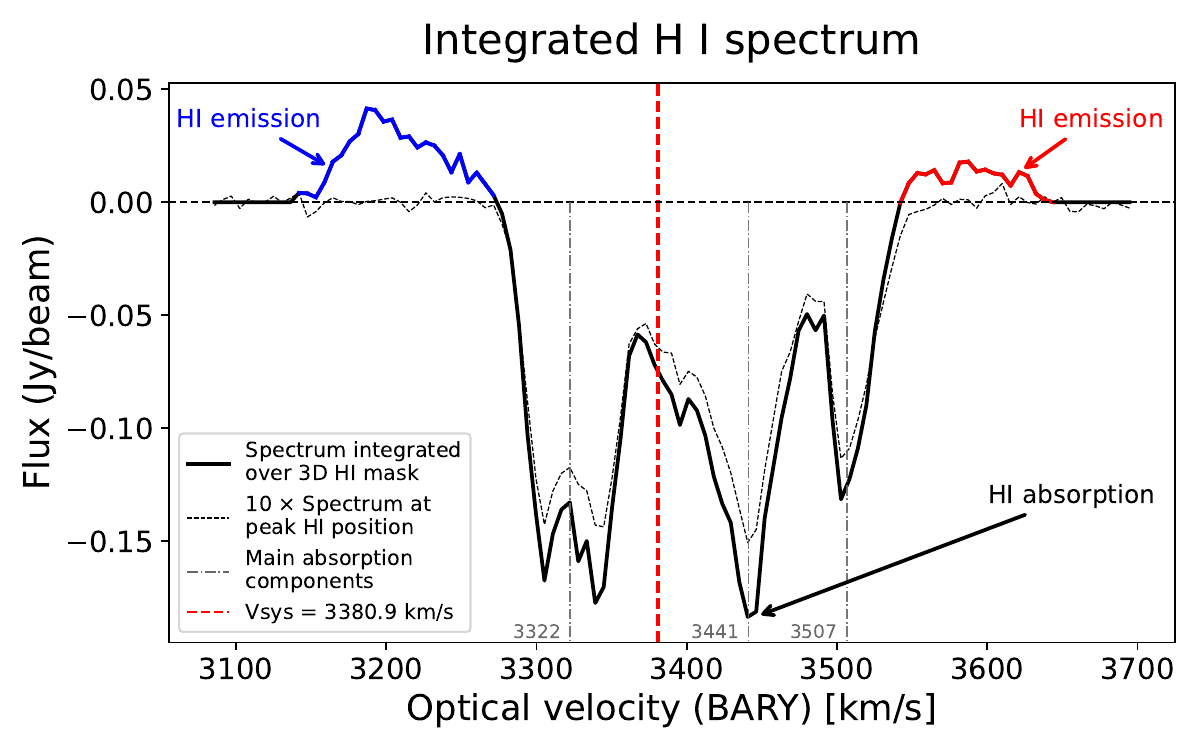}
    }
  \end{subfigure}
  \hfill
  \begin{subfigure}[b]{0.48\textwidth}
    \includegraphics[width=\textwidth]{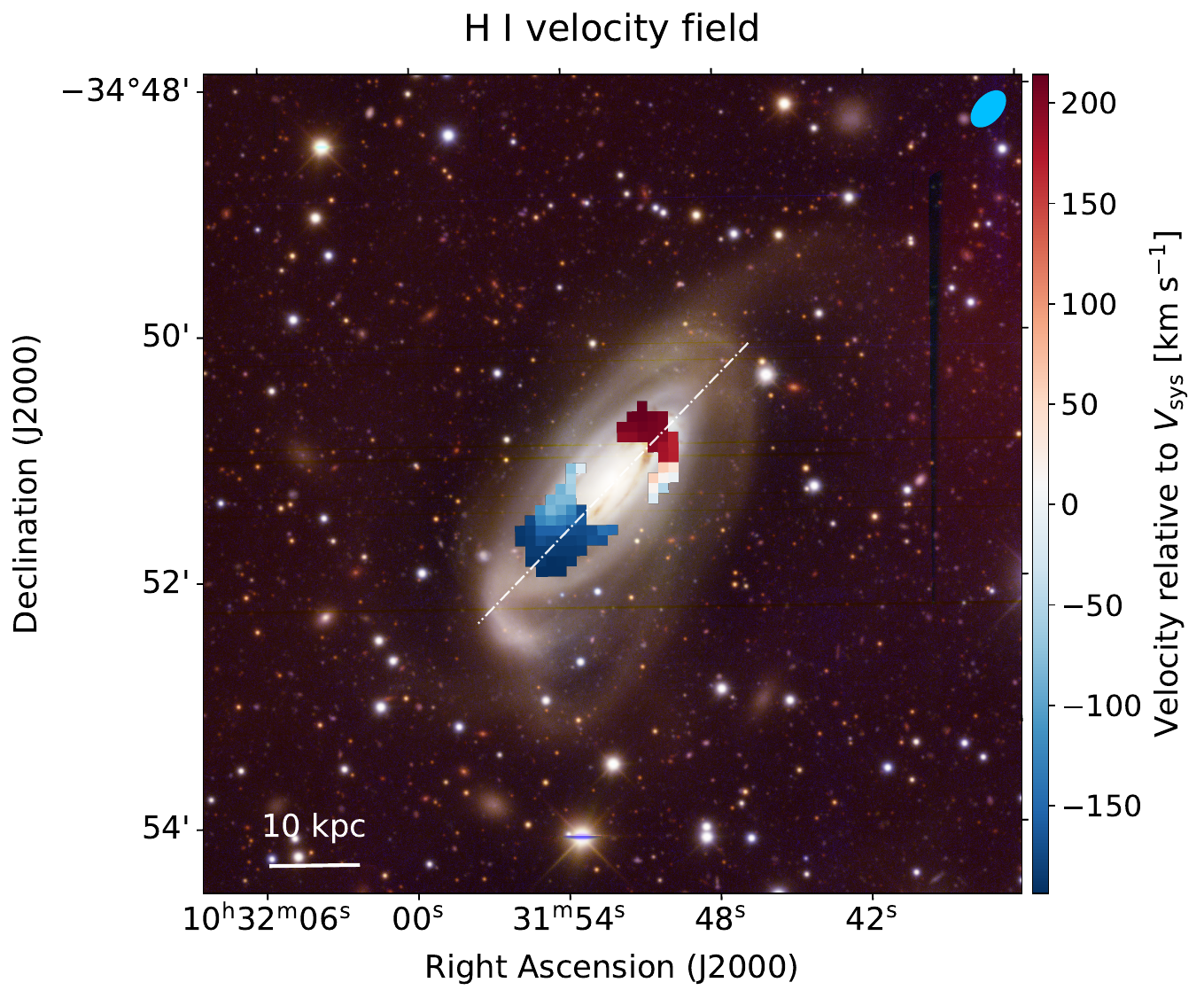}
  \end{subfigure}

\caption{
  Top left: Radio continuum contours (cyan) overlaid on the optical rgu composite of NGC~3281. The dashed yellow circles and labels identify optical features discussed in the text, including the optical blob, compact tail, and the upper and lower ``S'' features. Top right: \ion{H}{i} absorption (dashed blue) and emission (solid red) moment 0 contours overlaid on the optical rgu composite. We utilize the $16^{\prime\prime}$ resolution. We note that due to spatial overlap of emission and absorption, each pixel of the moment 0 map is composed of the net sum across the spectral axis of positive (emission) and negative (absorption) values, thus this plot is showing the component that dominates at each pixel. Bottom left: Integrated \ion{H}{i} spectrum within the 3D mask (thick solid line). Highlighted in blue and red is the emission part of the spectrum. The plot also shows the spectrum across the brightest absorption pixel, which coincides with the center of the galaxy (thin dashed line). The dashed red vertical line represents the systemic velocity of NGC~3281 computed in \citetalias{NGC3281_ALMA_2023} from CO data. The gray dash-dotted vertical lines mark the three main absorption components, centered at approximately 3322, 3441, and 3507~km~s$^{-1}$. Bottom right: Moment 1 of the \ion{H}{i} emission, also at $16^{\prime\prime}$ resolution. The white dash-dotted line shown in the overlay panels represents the optical major axis of the galaxy. The ellipses in the upper-left corners of the three image panels represent the corresponding synthesized beams.
}
  \label{fig:ngc3281_multipanel}
\end{figure*}

\subsection{Optical morphology}

Our DECam imaging of the Antlia cluster provides the highest quality optical images of NGC~3281 to date. In Fig.~\ref{fig:ngc3281_multipanel} we present a set of panels, where the optical rgu composite of NGC~3281 serves as background. This new optical view has clarified some key aspects of its morphology, as we can appreciate more clearly its disturbed morphology than what previous images in the literature might suggest \citep[e.g.][]{Storchi-Bergmann1992,NGC3281_ALMA_2023}. In addition to the previously seen bright and compact spiral tail on the south-east part of the galaxy, labeled as the ``Compact Tail'' in Fig.~\ref{fig:ngc3281_multipanel}, we now see two large diffuse tail-like structures on opposite sides of the disk. Together, they have a characteristic "S" morphology \citep{ToomreToomre1972}, labeled as the upper and lower ``S'' features in Fig.~\ref{fig:ngc3281_multipanel}, which is a strong indicator of past gravitational interactions. Notably, the tip of the ``Compact Tail'' is facing towards the end of the diffuse spiral tail on the south-west side, i.e. the ``Compact Tail'' is facing against the overall rotation direction of the galaxy, further reinforcing the disturbed nature. \citetalias{NGC3281_ALMA_2023} reported an optical blob, also seen here; located above the ``Compact Tail'' and east of the galaxy, which they hypothesize could be tied to a minor merger event. This feature is labeled as the ``Optical Blob'' in Fig.~\ref{fig:ngc3281_multipanel}.

\subsection{Radio continuum} \label{sec:rc_results}

In the top left panel of Fig.~\ref{fig:ngc3281_multipanel} we present the MeerKAT radio continuum emission at $1.276$ GHz and $7^{\prime\prime}$ resolution overlaid on the optical rgu composite, revealing the AGN kpc-scale outflows coming from the center of the galaxy, which extend perpendicularly to the galaxy's major axis in both directions. The one to the north has a projected length (down to the 3 $\sigma$ level) of $10$ kpc and the one to the south extends to $9.4$ kpc. The core region seen at the highest emission contour (24 $\sigma$) is mostly aligned with the minor axis and symmetric, albeit slightly narrower at the north-east side than the south-west end. Further south-west in this direction, there is a dense blob seen at the same contour level. 

The lowest emission contours (3, 6, 12 $\sigma$) show a much more asymmetric structure. Relative to the minor axis, the northern part is skewed towards the east. In the southern part, we see a large extension towards the east and a smaller portion also to the west. The overall shape of the outflows is reminiscent of that expected from frustrated outflows \citep{Mukherjee2018,Mukherjee2018b}, in which the interaction between the AGN-driven material and a dense, clumpy ISM can produce strong shocks and distort the outflow morphology, preventing the gas from expanding efficiently outwards. However, we suspect some of the asymmetric features are caused by background sources.

East of the outflow, we detect two isolated radio continuum blobs that are smaller than the beam size. One of them coincides with an optical counterpart that may correspond to a background galaxy. Further to the left is the ``Optical Blob'' mentioned in \citetalias{NGC3281_ALMA_2023}.

\subsection{\ion{H}{i} emission and absorption in NGC~3281}

In the top right panel of Fig.~\ref{fig:ngc3281_multipanel} we show the \ion{H}{i} emission and absorption in NGC~3281 at $16^{\prime\prime}$ resolution ($\sim3$ kpc). At this highest resolution, it is clear that the \ion{H}{i} emission does not extend farther than the optical disk, which is characteristic of a truncated \ion{H}{i} disk \citep[e.g.][]{Boselli2014}. 

In the bottom left panel of Fig.~\ref{fig:ngc3281_multipanel}, we show the integrated spectrum and the spectrum at the peak of the \ion{H}{i} absorption, which coincides with the center of the galaxy. The deep absorption dominates over the emission, especially close to the center of the galaxy, where there is little to no \ion{H}{i} emission. The absorption profile shows three main components centered at approximately $3322$, $3441$, and $3507~\mathrm{km s^{-1}}$, corresponding to $\Delta v \sim -59$, $+60$, and $+126~\mathrm{km s^{-1}}$ relative to the systemic velocity of the galaxy (taken from \citetalias{NGC3281_ALMA_2023}, see the following subsection), where the lowest velocity component contains additional substructure. The first two components resemble a double-peaked structure, symmetric in their central velocities around the systemic velocity of the galaxy, while the third component appears as an additional redshifted component. However, the decomposition of the central spectrum into emission and absorption components is highly degenerate, and we cannot determine with certainty the exact configuration of these components. We therefore present the simplest interpretation consistent with the observed spectrum, while acknowledging that alternative configurations may also reproduce the data.

In the bottom right panel of Fig.~\ref{fig:ngc3281_multipanel}, we show the intensity-weighted mean line of sight velocity map (i.e. the moment 1 map) of the \ion{H}{i} emission. The velocity map displays the overall gradient expected from a rotating disk. We note that the absorption was excluded from this plot to emphasize the emission components, which is why the velocity gradient does not show a smooth transition between the two sides of the disk. Including the absorption would show a continuous velocity gradient. On the approaching part (south), the peak of emission is around twice that in amplitude of the emission on the receding part (north). The emission is also less extended on the receding side, reaching only $\sim7.9$ kpc along the major axis down to the outermost contour at a column density of $6.6\times10^{19}~\mathrm{cm^{-2}}$, compared with $\sim10.5$ kpc on the approaching side. These asymmetries may reflect the differential response of a rotating gas disk to ram pressure, since gas on opposite sides of the disk can experience different relative motions with respect to the ICM wind, leading to unequal displacement or removal of gas \citep{Kenney2004,Bellhouse2021}.

\begin{figure}[ht!]
    \centering
    \includegraphics[width=0.48\textwidth]{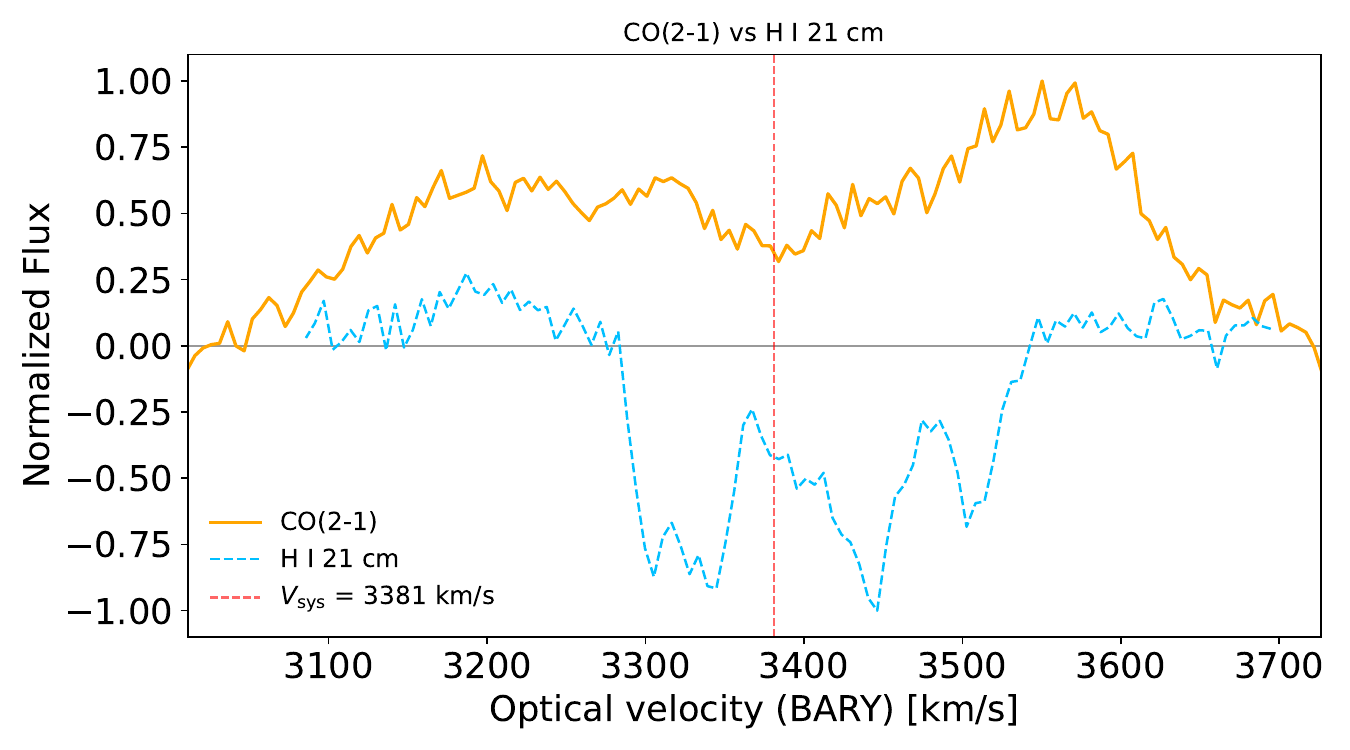}
    \caption{Integrated CO(2--1) and \ion{H}{i} spectra. The solid orange line shows the normalized CO spectrum obtained by summing, in each velocity channel, all spatial pixels within the projected 2D CO mask. The dashed light blue line shows the corresponding normalized \ion{H}{i} spectrum obtained using the 2D \ion{H}{i} mask. The red dashed vertical line marks the systemic velocity of NGC~3281, as calculated by \citetalias{NGC3281_ALMA_2023}.}
    \label{fig:COvsHI_bary}
\end{figure}

\begin{figure}[ht!]
    \centering
    \includegraphics[width=0.48\textwidth]{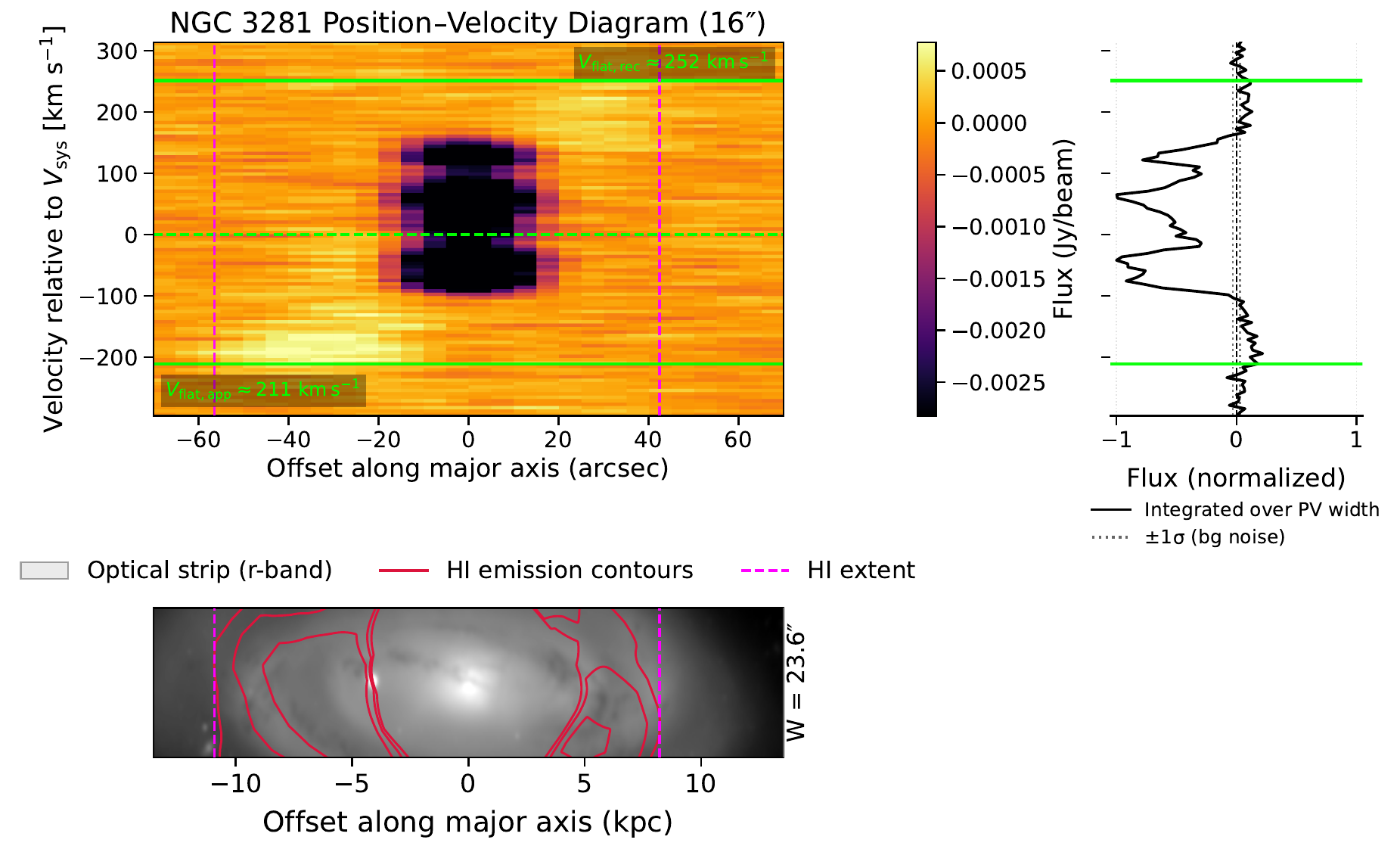}

\caption{Position-Velocity (PV) diagram of NGC~3281. This PV diagram is made from a slice along the major axis of NGC~3281 at the $16^{\prime\prime}$ resolution image. The width of the slice is $23.6^{\prime\prime}$, which corresponds to $\sim1.5$ times the size of the beam. This region is represented in the bottom panel, showing the optical strip and the overlaid \ion{H}{i} moment 0 emission from Fig.~\ref{fig:ngc3281_multipanel}. The magenta vertical lines represent the extent of the \ion{H}{i} emission as given by the lowest contour. On the right side we show the integrated spectrum (black solid line) over the selected PV slice. The dotted lines represent the standard deviation of the background (i.e. excluding pixels within the source mask) inside the PV region. The green horizontal lines represent our selected position of the flat part of the galaxy's rotation. These are measured relative to the systemic velocity of NGC~3281 (dashed green line centered at zero).}
    \label{fig:NGC3281PV}
\end{figure}

\subsection{Gas motions in NGC~3281}
\label{sec:kin_ngc3281}

The truncated and asymmetric \ion{H}{i} distribution described above makes the large-scale kinematics of NGC~3281 difficult to characterize from its integrated spectrum alone. Nevertheless, a measurement of the characteristic rotation velocity is required to quantify the motions of the gas and to estimate the dynamical quantities discussed later in this work. We therefore use a position--velocity analysis to measure the velocities reached by the approaching and receding sides of the \ion{H}{i} disk and derive an approximate value of $v_{\mathrm{flat}}$, the characteristic rotation velocity associated with the approximately flat, outer part of the rotation curve.

For this analysis, we first require a reliable systemic velocity against which the two sides of the disk can be measured. We use the ALMA CO(2--1) data from \citetalias{NGC3281_ALMA_2023} (project 2018.1.00211.S), with an angular resolution of $0.57^{\prime\prime}\times0.46^{\prime\prime}$. As used in \citetalias{NGC3281_ALMA_2023}, we used the ALMA pipeline-produced data cube and mask. The mask spans approximately $21^{\prime\prime}\times14^{\prime\prime}$. From these observations, they derived a systemic velocity of $v_{\rm sys,LSRK}=3332~\mathrm{km\,s^{-1}}$ using the radio velocity convention. We adopt this value because the molecular gas is more centrally concentrated and tightly bound to the galaxy than the \ion{H}{i}. We converted it to the barycentric optical convention, obtaining $v_{\rm sys}=3381~\mathrm{km\,s^{-1}}$.

In Fig.~\ref{fig:COvsHI_bary}, we compare the integrated CO and \ion{H}{i} spectra. The CO spectrum exhibits a double-peaked profile approximately centered on the adopted systemic velocity, as expected for emission from a rotating disk. In contrast, the \ion{H}{i} spectrum is strongly affected by absorption and is asymmetric with respect to the systemic velocity. We therefore measure the rotation velocities of the approaching and receding sides independently rather than assuming that the \ion{H}{i} profile is symmetric around $v_{\rm sys}$.

For this purpose, we constructed a position--velocity (PV) diagram of NGC~3281 using the $16^{\prime\prime}$-resolution \ion{H}{i} cube, as shown in Fig.~\ref{fig:NGC3281PV}. We extracted slices along the optical major axis using a length greater than the observed \ion{H}{i} extent. We tested slice widths corresponding to $0.5$, $1$, $1.5$, $2$, and $2.5$ times the beam size. We adopted a width of $1.5$ times the beam size, corresponding to $23.6^{\prime\prime}$, because the neighboring choices of one and two times the beam size produced similar results. The adopted slice is shown in the bottom panel of Fig.~\ref{fig:NGC3281PV}, while the resulting PV diagram is presented in the main panel.

We estimated $v_{\mathrm{rec,\,flat}}$ and $v_{\mathrm{app,\,flat}}$ from the outermost velocities traced by the three lowest contours on the receding and approaching sides, respectively. For each contour, we selected the velocity of the first channel in which the flux exceeds twice the background noise. The background noise was calculated as the standard deviation of the corresponding spectrum at each spatial position after excluding the spectral channels within the source mask. We then adopted the median of the three measurements on each side. The right panel of Fig.~\ref{fig:NGC3281PV} shows the spectrum integrated within the PV slice together with the corresponding integrated background noise, while the green horizontal lines indicate the selected median velocities.

Relative to the adopted systemic velocity, we obtain
$v_{\mathrm{rec,\,flat}}=252~\mathrm{km\,s^{-1}}$ and
$v_{\mathrm{app,\,flat}}=-211~\mathrm{km\,s^{-1}}$.
The difference between their absolute values likely reflects the asymmetric and truncated \ion{H}{i} distribution. After correcting for the inclination of the galaxy, $i=64^\circ$, we obtain
$v_{\mathrm{rec,\,flat}}=280~\mathrm{km\,s^{-1}}$ and
$v_{\mathrm{app,\,flat}}=-235~\mathrm{km\,s^{-1}}$.
We define the characteristic flat rotation velocity as the mean of their absolute values, yielding
$v_{\mathrm{flat}}=257~\mathrm{km\,s^{-1}}$.

The adopted inclination was derived from the large-scale optical isophotes \citep{Storchi-Bergmann1992}. Although \citetalias{NGC3281_ALMA_2023} obtained a somewhat different inclination of $i\sim73^\circ$ by modeling the central CO kinematics, we adopt the optical value because the \ion{H}{i} traces a more extended component of the galaxy. In addition, the molecular gas in the central regions is kinematically disturbed and shows signatures of both outflows and inflows \citepalias{NGC3281_ALMA_2023}.

Given the asymmetric and truncated nature of the \ion{H}{i} distribution, the derived value of $v_{\mathrm{flat}}$ should be regarded as an approximate characteristic rotation velocity. Nevertheless, it provides a useful estimate for calculating the dynamical quantities discussed in Section~\ref{disc_env}.

\subsection{NGC~3281 mass estimation}
\label{sec:NGC3281_hi_mass_budget}

Although measuring the remaining \ion{H}{i} mass in NGC~3281 directly is not possible because of the absorption at the center, we can alternatively apply the \ion{H}{i} size-mass relation \citep{Broeils&Rhee1997} to provide an estimate using the \ion{H}{i} emission extent. For this we compute the \ion{H}{i} diameter as $D_{\mathrm{H\,I}} = 16.9 ~\mathrm{kpc}$ ($87.5\arcsec$), by measuring the extent of the \ion{H}{i} at a column density of $1.25\times10^{20} $ $\text{cm}^{-2}$ along the major axis. Then we make use of the linear fit given in equation 2 from \cite{Wang2016}, from which we obtain a \ion{H}{i} mass of $M_{\mathrm{H\,I}} = (8.6 \pm 2.6)\times 10^8~M_\odot$. 

We can estimate the expected \ion{H}{i} mass for a galaxy like NGC~3281 using a couple of different methods: one is the optical size of the galaxy, typically used to compute the \ion{H}{i} deficiency \citep{Solanes1996}, such that

\begin{equation}
\log_{10}\!\left(h^{2} M_{\mathrm{H\,I,exp}}\right)
= c + d \,\log_{10}\!\left[ \left( \frac{h D_{25}}{\mathrm{kpc}} \right)^{2} \right],
\label{eq:bg09_d25_relation}
\end{equation}

where $M_{\mathrm{H\,I,exp}}$ is the expected \ion{H}{i} mass,  
$D_{25}$ is the optical diameter measured at the $\mu_{B}=25~\mathrm{mag\,arcsec^{-2}}$ isophote,  
$h = H_{0}/(100~\mathrm{km\,s^{-1}\,Mpc^{-1}})=0.70$,  
and $c=7.75 \pm 0.08$, $d=0.595 \pm 0.030$ are the coefficients given for a Sab galaxy, tabulated in table 3 from \cite{Boselli&Gavazzi2009}. We utilize a value of $D_{25} = 185.4 \pm 8.7^{\prime\prime}= 35.9 \pm 1.7~{\rm kpc}$ from HyperLEDA \citep{Makarov2014}. This method yields a value of $M_{\mathrm{H\,I,exp}} 
= 5.3^{+4.9}_{-2.6}\times10^9~M_\odot$ (Logarithmic intrinsic scatter of $\sigma_{\mathrm{int}} = 0.26$~dex; \citealt{Solanes1996}).

Another method we consider is the $M_{*}$–$M_{\mathrm{H\,I}}$ relation. For this we picked the WISE stellar mass of $\log_{10}(M_{*}/\mathrm{M}_{\odot}) = 9.60 \pm 0.05$ from \citetalias{Hess2015}, and use it on the $M_{*}$–$M_{\mathrm{H\,I}}$ fit from equation 9 in \cite{Parkash2018}. We obtain a value of $M_{\mathrm{H\,I,exp}} = 2.1^{+3.2}_{-1.3}\times10^{9}\,M_\odot$ (Logarithmic intrinsic scatter of $\sigma_{\mathrm{int}} = 0.4$~dex; \citealt{Parkash2018}).

To get a single estimate we combined both methods using a generalized least squares average in logarithmic space (see Appendix~\ref{app:gls_combination}). Because $D_{25}$ and $M_{*}$ trace related properties, we used a correlation coefficient of $0.5$. Ultimately, we obtain $M_{\mathrm{H\,I,exp}} = 4.5^{+4.0}_{-2.1} \times 10^{9}\ \mathrm{M_\odot}$. 

Using our value of the remaining \ion{H}{i} mass in the galaxy $M_{\mathrm{H\,I}}$ and the ``healthy'' \ion{H}{i} mass expectation $M_{\mathrm{H\,I,exp}}$, we find that NGC~3281 has lost $\sim 81\%$ of its \ion{H}{i} content, due to environmental processes. If we consider the extreme ends of the uncertainties in both quantities, the missing fraction lies somewhere between $\sim 53\%$ and $\sim93\%$. Therefore, NGC~3281 has lost more than half of its original \ion{H}{i} content.

\subsection{Environment of NGC~3281}

\begin{figure*}[t!]
    \sidecaption
    \includegraphics[width=12cm]{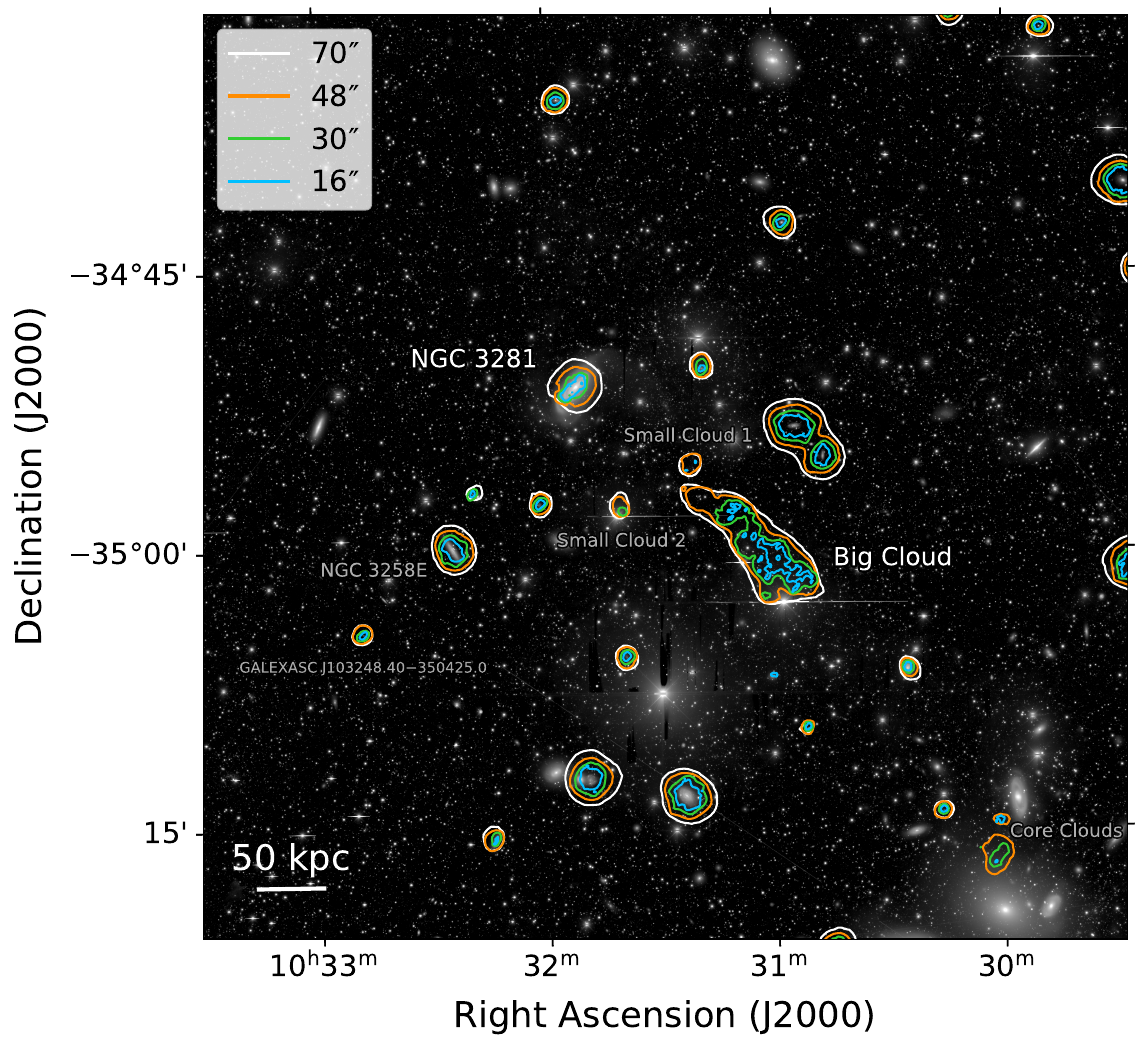}
    \caption{
    Vicinity around NGC~3281 in the optical ($r$-band), overlaid with the moment-0 maps of the \ion{H}{i} detections for each resolution; white, orange, green, and sky blue from lowest to highest resolution, respectively.
    The contours around NGC~3281 include both emission and absorption.
    Each contour was computed at the level of $3\sigma_{\mathrm{NGC3281}}\Delta v$ assuming $\Delta v = 20~\mathrm{km\,s^{-1}}$, corresponding to column densities of
    $5.3\times10^{18}$,
    $8.2\times10^{18}$,
    $2.1\times10^{19}$,
    and $6.6\times10^{19}\ \mathrm{cm}^{-2}$
    from lowest to highest resolution, respectively.
    }
    \label{fig:mom0_surroundings}
\end{figure*}

\begin{figure*}[t!]
    \centering

    \includegraphics[width=0.89\textwidth]{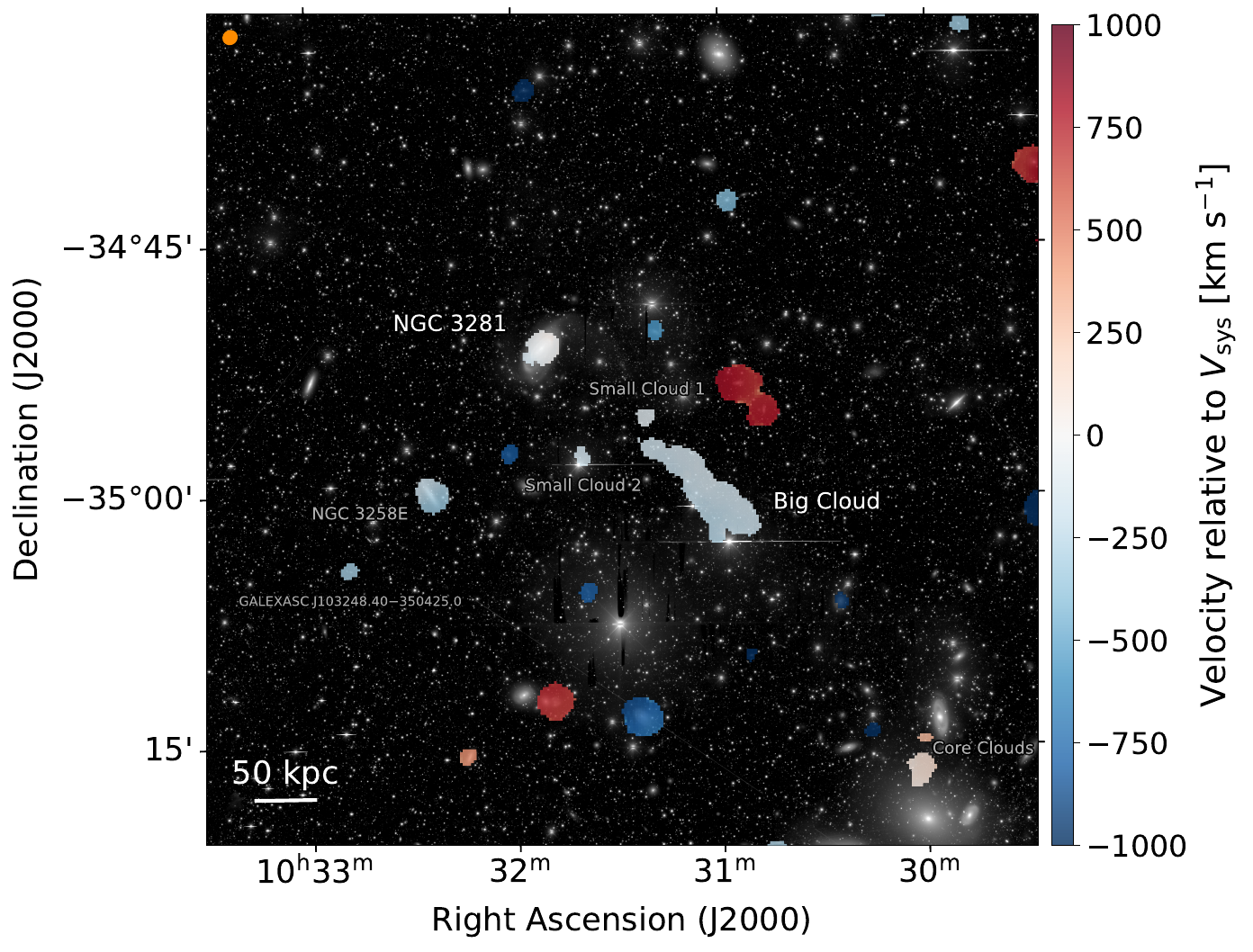}

    \vspace{0.2em}

    \includegraphics[width=\textwidth]{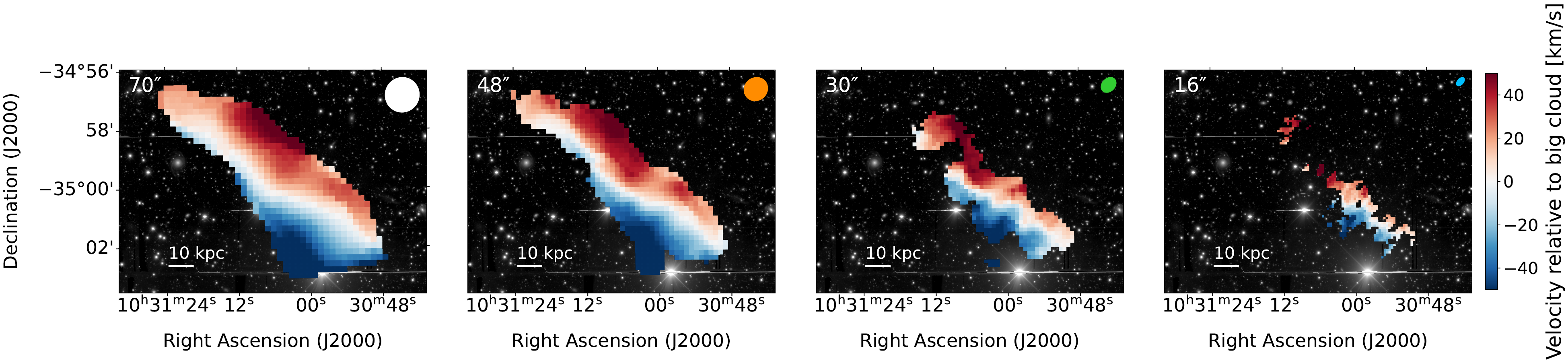}

    \vspace{0.2em}

    \includegraphics[width=\textwidth]{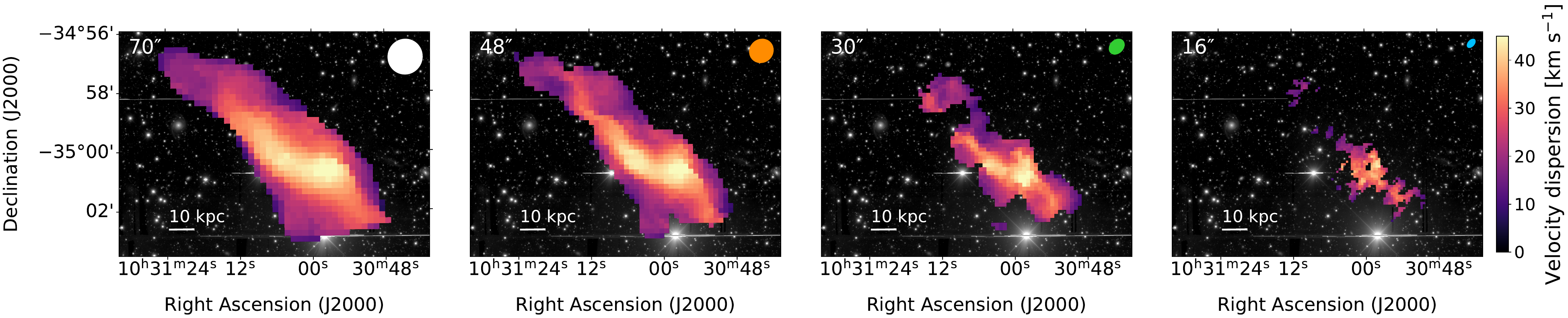}

    \caption{Top: Moment-1 velocity field of the \ion{H}{i} in the vicinity of NGC~3281 overlaid on the optical ($r$-band) image at $48^{\prime\prime}$ resolution. Middle: Moment-1 velocity maps of the \ion{H}{i} ``Big Cloud'' at $70^{\prime\prime}$, $48^{\prime\prime}$, $30^{\prime\prime}$, and $16^{\prime\prime}$ resolution (from left to right). Bottom: Corresponding moment-2 velocity dispersion maps of the \ion{H}{i} ``Big Cloud'' at the same resolutions. Velocities in the moment-1 maps are centered on the systemic velocity of NGC~3281 (top) and on the flux-weighted systemic velocity of the Big Cloud (middle), computed above a $3\sigma_{\mathrm{NGC3281}}\Delta\nu$ threshold. Ellipses indicate the synthesized beams, colored according to their respective resolution as in Fig.~\ref{fig:mom0_surroundings}.
    }
    \label{fig:mom1_combined}
\end{figure*}

In Fig.~\ref{fig:mom0_surroundings} we present the \ion{H}{i} moment 0 distribution overlaid on top of the optical vicinity of NGC~3281, for each of our different resolutions. The \ion{H}{i} moment-0 contours are shown in different colors computed at the level of $3\sigma_{\text{NGC~3281}}\Delta \nu$, where $\sigma_{\text{NGC~3281}}$ is the level of RMS noise around the mask of NGC~3281 at the respective resolution, calculated by \sofiatwo, and the channel width $\Delta\nu$ is set at a standard value of $\Delta\nu = 20$ km/s. In addition, in Fig.~\ref{fig:mom1_combined} (top panel) we show the velocity map (moment 1) of the $48^{\prime\prime}$ resolution in the same region as in Fig.~\ref{fig:mom0_surroundings}, where the line of sight velocity is centered at the systemic velocity of NGC~3281. We do this to give a sense of the relative proximity of the sources around NGC~3281.

The majority of the \ion{H}{i} sources in this region of the sky have an optical counterpart, i.e., they belong to a galaxy. Among these, NGC3258E is the closest galaxy in redshift to NGC~3281 (south-east of NGC~3281), with a mean velocity difference of $300$ km/s. Unlike NGC~3281, however, NGC3258E has a larger \ion{H}{i} extent than its optical disk. This suggests that it still holds a ``healthy'' amount of \ion{H}{i}, and no obvious sign of disturbance. South-east of NGC3258E there is another galaxy, GALEXASC~J103248.40$-$350425.0, centered at $\alpha_{\mathrm{J2000}} = 10^\mathrm{h}32^\mathrm{m}48.41^\mathrm{s}$ and $\delta_{\mathrm{J2000}} = -35^\circ04^\prime25.0^{\prime\prime}$. This source is the second closest galaxy in redshift to NGC~3281, with a velocity difference of $350$ km/s. Its \ion{H}{i} distribution appears comparable in extent to its optical counterpart.

\subsection{Environment of NGC~3281: The \ion{H}{i} clouds}

From the combined multi-resolution \ion{H}{i} maps shown in Fig.~\ref{fig:mom0_surroundings}, we identify $5$ sources without obvious galaxy counterparts within $200$ km/s of NGC~3281. We refer to these as ``clouds'' of \ion{H}{i}. Three of these clouds are located within $\sim100$ kpc of NGC~3281, while the other two are found farther away toward the cluster center.

The most notable source is the very extended source starting about $90$ kpc south-west away from NGC~3281, already discovered in \citetalias{Hess2015}. We have called this source the ``Big Cloud'', and it is one of the largest \ion{H}{i} sources found in the entirety of Antlia in terms of its linear size. It is also one of the most \ion{H}{i} massive systems in the cluster. In Fig.~\ref{fig:mom1_combined} we show the
moment-1 and moment-2 maps of the Big Cloud at all four resolutions. The most striking feature is its elongated morphology, reaching up to $122$ kpc in length at the lowest resolution ($70^{\prime\prime}$) and $76$ kpc at the highest ($16^{\prime\prime}$). The velocity distribution
shows a pattern reminiscent of a rotating disk that is oriented along the minor axis of NGC~3281 (see bottom right panel in Fig.~\ref{fig:ngc3281_multipanel}), such that the north-west side is receding and the south-east side is approaching. The moment-2 maps show velocity dispersions ranging from approximately 10 to 45 km\,s$^{-1}$ across the cloud, with the
highest values spatially coinciding with the transition region between
the blueshifted and redshifted sides seen in the moment-1 maps. The mass of the cloud is $M_{\mathrm{H\,I,Big Cloud}} = 6.35 \times 10^{8}\ \mathrm{M_\odot}$. 

\begin{figure*}[t!]
    \sidecaption
    \includegraphics[width=12cm]{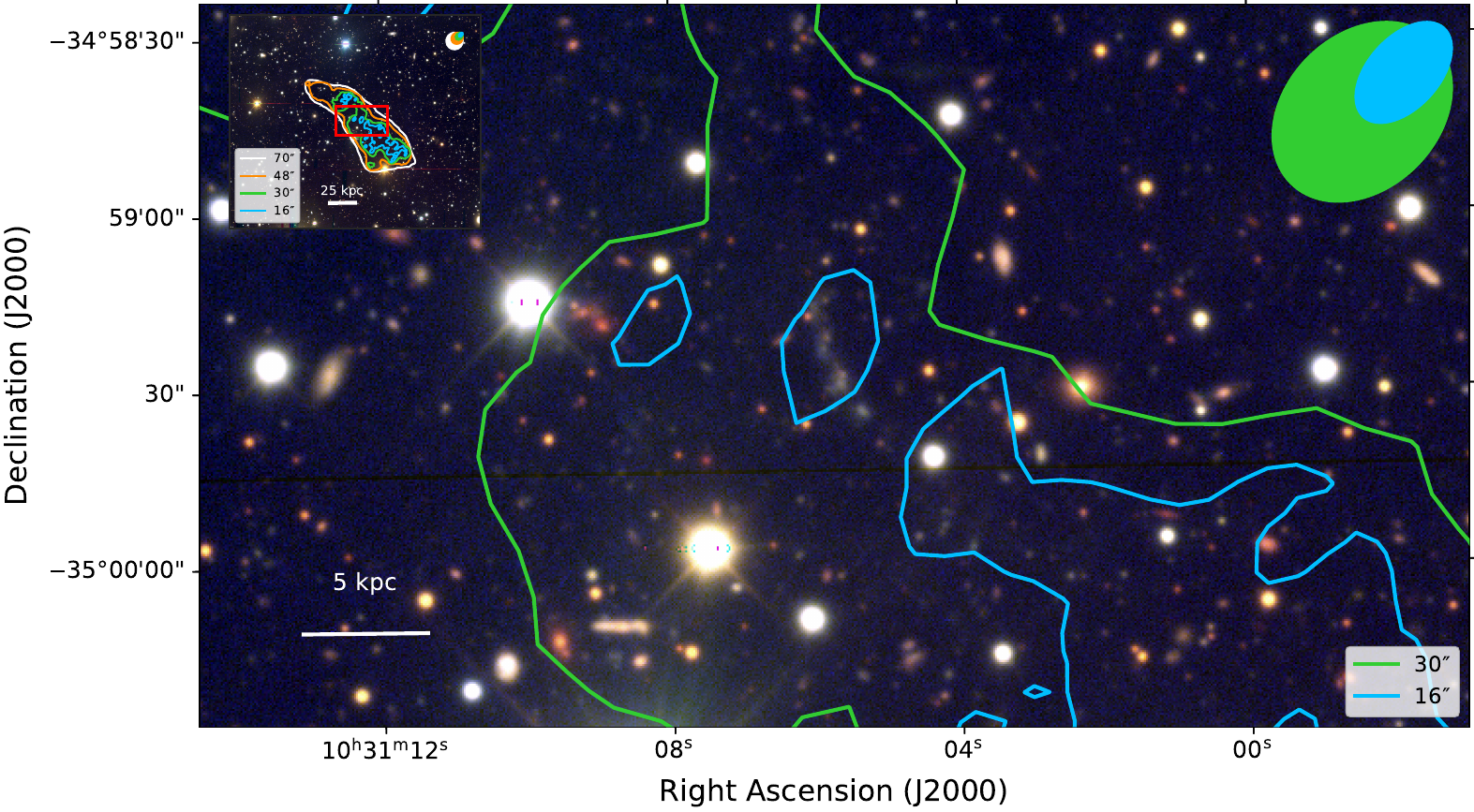}
    \caption{Zoomed-in view of the Big \ion{H}{i} Cloud. The background image is a DECam optical rgu composite, displayed to highlight faint diffuse optical emission. The zoom reveals a faint, diffuse, elongated, and clumpy optical feature projected within the highest-resolution \ion{H}{i} contour near the peak of the Big Cloud. The main panel displays only the two highest-resolution \ion{H}{i} moment-0 contours from Fig.~\ref{fig:mom0_surroundings}. The inset shows the larger-scale \ion{H}{i} distribution of the Big Cloud with the full set of contours from Fig.~\ref{fig:mom0_surroundings}. The red rectangle marks the region shown in the main panel, and the ellipses indicate the synthesized beams of the \ion{H}{i} data shown in the main panel.}
    \label{fig:bigcloud_zoom}
\end{figure*}

A zoomed-in view of the Big Cloud is shown in Fig.~\ref{fig:bigcloud_zoom}. In the DECam rgu image, we identify a small, faint, diffuse, elongated, and clumpy optical feature within the highest-resolution \ion{H}{i} contour, near the \ion{H}{i} peak. It is spatially extended rather than point-like and appears bluer than the other extended sources in the surrounding field. Its color, clumpy structure, and coincidence with an \ion{H}{i} peak make it a candidate optical counterpart to the gas. However, because it occupies only a small fraction of the Big Cloud, the imaging alone cannot establish a physical association. It may nevertheless trace stellar debris or localized star formation within the stripped material.  We note that the southern portion of the Big Cloud is severely impacted by the PSF wings of a bright star which prevents further investigation at this time, but that a careful study of the intracluster light in Antlia including characterizing star formation in the cloud will be the topic of a future paper.

Nearby, we find two other less massive clouds: ``Small Cloud 1'' and ``Small Cloud 2''. They are located at projected distances of $\sim75$ kpc and $\sim70$ kpc from NGC~3281, respectively. Their masses are $M_{\mathrm{H\,I,S1}} = 1.31 \times 10^{7}\ \mathrm{M_\odot}$ and $M_{\mathrm{H\,I,S2}} = 1.29 \times 10^{7}\ \mathrm{M_\odot}$, respectively. For Small Cloud 1 (directly on the top east edge of the Big Cloud) there is a similar velocity orientation as the Big Cloud, but less defined. And for Small Cloud 2 the velocity distribution does not show an ordered velocity gradient. 

Farther away from NGC~3281 in the south-west direction ($\sim380$ kpc), there are two clouds near the cluster center, next to one of Antlia's BCGs: NGC~3268. We have called these the ``core clouds''. These clouds are located at projected distances of $\sim20$--$65$ kpc from the Antlia cluster center. The smallest one on top has a mass of $M_{\mathrm{H\,I,C1}} = 8.05 \times 10^{6}\ \mathrm{M_\odot}$ and the one below has a mass of $M_{\mathrm{H\,I,C2}} = 6.42 \times 10^{7}\ \mathrm{M_\odot}$. Both have a rotating-like velocity gradient, but not aligned with the orientation of NGC~3281 like in the case of the Big Cloud. 

All these \ion{H}{i} clouds, except for the Big Cloud, are new detections, as they were not detected by \citetalias{Hess2015}. Small
Clouds~1 and~2, together with the less massive of the two Core Clouds, have \ion{H}{i} masses below the $3\sigma$ mass sensitivity of $4.49\times10^{7}$~M$_\odot$ reported by \citetalias{Hess2015}, demonstrating the importance of the improved mass sensitivity and angular resolution of the MeerKAT observations.

\begin{figure*}[t!]
    \sidecaption
    \includegraphics[width=12cm]{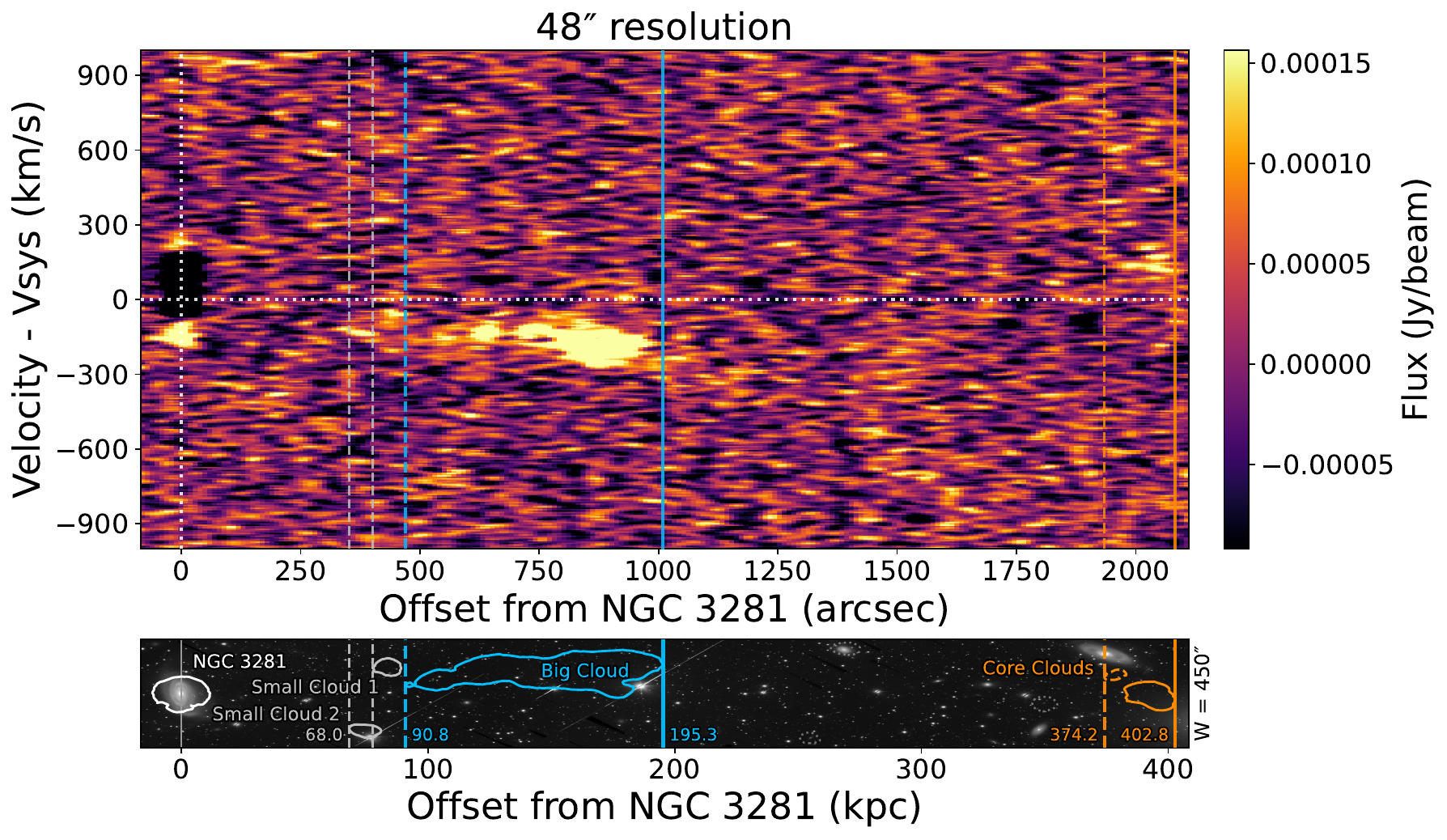}
    \caption{Position-Velocity (PV) diagram of the region along the direction starting at NGC~3281 and ending at the ``core clouds''. This PV slice was made with the $48^{\prime\prime}$ resolution image, on a rectangular slice with a width of $450^{\prime\prime}$. This is shown on the bottom subpanel, which shows the optical ($r$-band) slice with the $48^{\prime\prime}$ resolution moment 0 \ion{H}{i} sources overlaid on top. For display, the PV diagram was smoothed along the velocity axis using a 3-channel boxcar. We highlight the sources that are within $200$ km/s of the systemic velocity of NGC~3281: the ``Big cloud'' (cyan), the ``small clouds'' $1$ and $2$ (gray), and the ``core clouds'' (orange). Other sources in the region are marked with a dim dashed gray contour. Gray vertical lines (dashed) mark the closest points from NGC~3281 to the ``small clouds'' 1 and 2. Cyan vertical lines mark the closest (dashed) and farthest (solid) points from NGC~3281 to the ``Big cloud''. Orange vertical lines mark the closest (dashed) and farthest (solid) points from NGC~3281 to the ``Core clouds''.}
    \label{fig:BigPV}
\end{figure*}

Given how close these sources are in redshift to NGC~3281, and the fact they are aligned along the direction toward the cluster center, we constructed a PV diagram using a slice that goes from NGC~3281 all the way to the Core Clouds in Fig.~\ref{fig:BigPV}. We utilized the $48^{\prime\prime}$ image and a slice width of $450^{\prime\prime}$. The slice is shown below the PV diagram in Fig.~\ref{fig:BigPV}, with the $48^{\prime\prime}$ \ion{H}{i} moment 0 contours overlaid on top of the optical. From this plot it is clear how the three nearby clouds are within $200$ km/s on the blue side relative to NGC~3281 systemic velocity, and the core clouds are also within $200$ km/s, but on the red side. 

\section{Discussion}
\label{sec:discussion}
In this section, we explore the recent evolutionary history of NGC~3281 and its connection with the Big Cloud and surrounding smaller \ion{H}{i} clouds. We discuss the potential physical processes that lead to their current state. Finally, we relate these findings back to the AGN activity in NGC~3281.

\subsection{NGC~3281 past environmental effects and the origin of the Big \ion{H}{i} cloud}
\label{disc_env}

Our results support a scenario in which NGC~3281 has been significantly affected by its cluster environment, with RPS playing a dominant role in shaping its present-day \ion{H}{i} distribution. This is indicated by the truncated \ion{H}{i} disk of NGC~3281, the elongated morphology of the Big Cloud, and the strongly one-sided distribution of \ion{H}{i} debris, with all detected clouds located to the south-west of the galaxy, toward the cluster center. Such a configuration is consistent with RPS acting on an infalling galaxy that has passed pericenter and is now moving away from the cluster core.

At the same time, RPS alone is insufficient to explain the observed gas morphology. Most notably, the Big \ion{H}{i} Cloud is fully disconnected from NGC~3281, whereas in many RPS systems stripped gas remains at least partially connected to the host galaxy \citep[e.g.][]{Gavazzi1995,Chen2020,Hess2022}. In addition, the Big Cloud exhibits a velocity distribution aligned with the rotation of NGC~3281, suggesting that it inherited its kinematic imprint from the galaxy. The moment-2 maps show the highest velocity dispersions at the interface between the blueshifted and redshifted sides of the cloud, consistent with the overlap of gas with different line-of-sight velocities within the same beam. The presence of tidal optical features, including the upper and lower ``S'' features and the ``Compact Tail'' shown in Fig.~\ref{fig:ngc3281_multipanel}, further indicates that NGC~3281 has experienced a gravitational perturbation. We therefore argue that a gravitational interaction likely played an important role by loosening the gas reservoir without erasing its large-scale rotational coherence, allowing ram pressure to efficiently detach and displace the gas while preserving its observed kinematic imprint, in a similar manner to RPS examples observed in the Fornax cluster \citep{Serra2023}. In this framework, the nearby smaller clouds are also likely to be connected to the same event.

Accounting for uncertainties in the expected \ion{H}{i} mass of NGC~3281, the combined mass of the Big Cloud and the two Small Clouds would represent between approximately $\sim9\%$ and $\sim44\%$ (with a central estimate of $\sim18\%$) of the missing \ion{H}{i}. This implies that a non-negligible fraction of the stripped gas has survived in the ICM rather than being rapidly mixed or ionized.

In this context, the Big Cloud may represent the most prominent remnant of an RPS tail associated with NGC~3281. The Big Cloud lacks an obvious galaxy counterpart; however, the zoomed DECam rgu image reveals a small, faint, diffuse, elongated, and clumpy optical feature projected near the \ion{H}{i} peak. Its physical association with the \ion{H}{i} gas cannot be established from the imaging alone, and the feature occupies only a small fraction of the full cloud. Nevertheless, if physically associated, its bluish color, clumpy structure, and limited spatial extent would favor localized in situ star formation within the stripped tail \citep[e.g.][]{Gavazzi1995,Gullieuszik2023} over an origin as stellar debris from the weak gravitational perturbation that may have facilitated the gas stripping, although the latter cannot be excluded.

However, even at the highest angular resolution, the Big Cloud reaches only modest \ion{H}{i} column densities, with a peak \ion{H}{i} column density of
$N_{\mathrm{H\,I,peak}}\approx2.7\times10^{20}\,\mathrm{cm^{-2}}$, corresponding to a beam-averaged gas surface density of $\Sigma_{\mathrm{H\,I,peak}}\approx2.1\,M_\odot\,\mathrm{pc^{-2}}$,
well below the canonical threshold typically associated with widespread star formation \citep{LeydeRoberto1998,Bigiel2008}. Although unresolved sub-kpc density enhancements cannot be excluded at our spatial resolution, the observed gas surface densities suggest that star formation within the cloud would be inefficient overall and, if present, likely localized rather than widespread. At the same time, the estimated timescales since stripping are comparable to the expected fading times of optical RPS tails. In high-mass clusters, optical RPS tails are estimated to persist for $659^{+281}_{-281}$ Myr after pericenter \citep{Salinas2024}. Assuming a passage near the cluster center, the characteristic time since NGC~3281 passed pericenter can be estimated as $\sim630$ Myr, based on its projected clustercentric distance ($420$ kpc) and the Antlia velocity dispersion ($656~\mathrm{km\,s^{-1}}$). For a relatively massive galaxy such as NGC~3281, the combination of a weak gravitational perturbation and subsequent RPS may have dispersed the stripped gas over large spatial scales, preventing it from reaching the high densities required for efficient star formation across most of the cloud.

Despite evidence for a gravitational perturbation, the stellar disk of NGC~3281 remains largely intact, indicating that any interaction must have been relatively weak. We do not find any obviously perturbed galaxy in the vicinity of NGC~3281 that could have been responsible for the interaction. However, given the inferred trajectory of NGC~3281 through the cluster center, tidal perturbations associated with the cluster potential or interactions near NGC~3268 may also have contributed to disturbing the gas reservoir. The ``Compact Tail'' observed to the south of NGC~3281 may represent a remnant of such an interaction. Alternatively, if the perturbing companion has already merged with or been disrupted by NGC~3281, the interaction could instead correspond to a past minor merger.

The presence of additional \ion{H}{i} clouds near the cluster center at a similar redshift to NGC~3281 suggests that they may be physically connected to its past environmental history. Their spatial and kinematic configuration is illustrated by the PV diagram in Fig.~\ref{fig:BigPV}, which shows NGC~3281 and the nearby \ion{H}{i} structures within the same velocity range. Given that NGC~3281 is likely an infalling system, one possible scenario is that the galaxy crossed the cluster center, where it would have experienced its maximum ram pressure and likely developed a stripped gas tail. As the galaxy subsequently moved away from the cluster core, it would have passed through the region currently occupied by the Core Clouds. If so, the interaction or stripping event responsible for the present state of NGC~3281 may have occurred near the cluster core, potentially involving interactions with the massive central galaxies.

For the Core Clouds to be physically connected to NGC~3281, the stripped gas must both fully detach from the galaxy and survive in the ICM until the present day. Adopting the velocity dispersion of the Antlia cluster, $\sigma = 656$~km~s$^{-1}$ \citepalias{Hess2015}, as a characteristic orbital velocity, and a projected separation of $d_{\mathrm{NGC3281,CC}} \sim 400$~kpc between NGC~3281 and the Core Clouds, the implied survival timescale is $t_{\mathrm{CC}} \sim d_{\mathrm{NGC3281,CC}} / \sigma \sim 600$~Myr.

As NGC~3281 continues to move away from the cluster core, similar considerations apply to the origin of the Big Cloud and the nearby smaller \ion{H}{i} clouds, although the required survival times are shorter due to their closer proximity. Using the projected separation to the farthest extent of the Big Cloud, $d_{\mathrm{NGC3281,BC}} \sim 200$~kpc, yields a characteristic timescale of $t_{\mathrm{BC}} \sim 300$~Myr, roughly half of that inferred for the Core Clouds. 

Using the \ion{H}{i} radius of $R_{\mathrm{H\,I}}\sim8.5$ kpc derived in Section~\ref{sec:NGC3281_hi_mass_budget}, and the $v_{\mathrm{flat}}=257.2$ km/s rotation velocity measurement of NGC~3281 (see Section \ref{sec:kin_ngc3281}), we additionally estimate a characteristic galactic dynamical timescale of 
$t_{\mathrm{dyn,gal}} = 2\pi R_{\mathrm{H\,I}} / v_{\mathrm{flat}} \sim 200~\mathrm{Myr}$ 
for NGC~3281. This suggests that the disturbed gaseous structures could plausibly survive over at least one galactic dynamical timescale after the stripping event.

One of the earliest well-studied observational examples of a similar phenomenon is the discovery of a large, detached \ion{H}{i} plume associated with NGC~4388 in the Virgo cluster, where stripped neutral gas was shown to survive for \(\gtrsim100\) Myr in the ICM \citep{Oosterloo2005}, consistent with our current findings. In that system, the \ion{H}{i} plume is blueshifted relative to NGC~4388 by approximately \(250~{\rm km\,s}^{-1}\). A comparable offset is seen in NGC~3281, where the center of the Big Cloud is blueshifted relative to the galaxy by approximately \(200~{\rm km\,s}^{-1}\), as shown in the PV diagram in Fig.~\ref{fig:BigPV}. Since NGC~3281 is redshifted relative to the central Antlia galaxies, this blueshift is consistent with stripped gas being decelerated along the line of sight toward the cluster velocity. The comparison has some limitations. The NGC~4388 plume shows a more continuous velocity connection to its host galaxy, whereas in NGC~3281 the projected gap between the galaxy and the \ion{H}{i} cloud is considerably larger.

While the association between NGC~3281 and the Big Cloud, as well as the nearby smaller clouds, is strongly supported by their spatial and kinematic properties, the connection to the Core Clouds remains more speculative. Nevertheless, given the inferred trajectory of NGC~3281 through the cluster core, such a connection remains plausible. One possibility is that the gravitational perturbation affecting NGC~3281 was not a single impulsive event, but instead an ongoing minor merger that disturbed the galaxy over an extended period during its infall. Repeated weak perturbations could have progressively lowered the binding of the cold gas, allowing RPS to detach material in multiple episodes during the galaxy’s infall and potentially giving rise to detached \ion{H}{i} clouds at different locations along the galaxy’s trajectory.

\subsection{RPS constraints on the \ion{H}{i} truncation radius}
\label{sec:RPS_analysis}

To investigate whether RPS can account for the truncated
\ion{H}{i} disk of NGC~3281, we use the Gunn \& Gott condition,

\begin{equation}
    P_{\rm ram}
    =
    \rho_{\rm ICM}v_{\rm rel}^{2}
    \gtrsim
    2\pi G\Sigma_{\star}\Sigma_{\rm gas}
    \equiv
    P_{\rm grav},
    \label{eq:GunnGott_condition}
\end{equation}

where \(\rho_{\rm ICM}\) is the ICM mass density,
\(v_{\rm rel}\) is the velocity of the galaxy relative to the ICM, and \(\Sigma_{\star}\) and \(\Sigma_{\rm gas}\) are the stellar and gas surface densities of the galaxy, respectively. The quantity \(P_{\rm grav}\) is the gravitational restoring pressure of the disk.

The aim of this calculation is to estimate where in the Antlia cluster NGC~3281 could have experienced enough ram pressure to truncate the \ion{H}{i} disk down to its present observed edge. We therefore evaluate the gravitational restoring pressure at the present \ion{H}{i} edge and determine the clustercentric radius at which the Antlia ICM density would satisfy Eq.~\ref{eq:GunnGott_condition}.

We define the observed \ion{H}{i} edge from the low-column-density extent of the detected \ion{H}{i} emission. In the moment-0 map (top-right panel of Fig.~\ref{fig:ngc3281_multipanel}), the second-lowest positive \ion{H}{i} contour provides the lowest robust contour tracing the significant extent of the \ion{H}{i} disk. This
contour coincides closely with the \(N_{\mathrm{H\,I}}=1.25\times10^{20}~{\rm cm}^{-2}\) level commonly used to define \ion{H}{i} diameters, and we therefore adopt this column-density level as the observed \ion{H}{i} edge of NGC~3281. This gives \(D_{\mathrm{H\,I}}=16.9\) kpc (\(87.5''\)), at the adopted distance of \(D=39.9\) Mpc.

At this column density, the \ion{H}{i} surface density is
\(\Sigma_{\mathrm{H\,I}}=1.0~M_{\odot}\,{\rm pc}^{-2}\). Including a factor
of 1.36 to account for helium, we adopt \(\Sigma_{\rm gas}=1.36~M_{\odot}\,{\rm pc}^{-2}\). The local stellar
surface density at the \ion{H}{i} edge was measured from WISE W1
imaging, using the AllWISE Atlas image products \citep{Cutri2021} from the Wide-field Infrared Survey Explorer \citep[WISE;][]{Wright2010}. We used two apertures placed along the galaxy major axis, one
on each side of NGC~3281, centered where the major axis intersects the
adopted \ion{H}{i} edge contour. The arithmetic mean of the two
aperture measurements gives
\(\Sigma_{\star}=3.7\times10^{2}~M_{\odot}\,{\rm pc}^{-2}\). The WISE
W1 photometry, aperture placement, and conversion from W1 luminosity
surface density to stellar surface density are described in
Appendix~\ref{app:stellar_surface_density}.

Combining the stellar and gas surface densities gives a gravitational
restoring pressure at the observed \ion{H}{i} edge of

\begin{equation}
    P_{\rm grav}
    =
    2\pi G\Sigma_{\star}\Sigma_{\rm gas}
    =
    9.3\times10^{-12}~
    {\rm dyn\,cm}^{-2}.
    \label{eq:Pgrav_NGC3281}
\end{equation}

To compare this restoring pressure with the Antlia ICM profile, we write
\(\rho_{\rm ICM}=\mu_{\rm e}m_{\rm p}n_{\rm e}\), where \(n_{\rm e}\)
is the electron density and \(m_{\rm p}\) is the proton mass. We adopt
\(\mu_{\rm e}=1.18\), appropriate for a fully ionized
hydrogen--helium plasma with hydrogen mass fraction \(X=0.70\). This
corresponds to \(n_{\rm e}/n_{\rm H}=(1+X)/(2X)\simeq1.21\), consistent
with the standard ICM convention given by \citet{Sarazin1986}. The
critical electron density required for ram pressure to balance the
gravitational restoring pressure is then

\begin{equation}
    n_{\rm e,crit}(v_{\rm rel})
    =
    \frac{P_{\rm grav}}
    {\mu_{\rm e}m_{\rm p}v_{\rm rel}^{2}}
    =
    \frac{
    2\pi G\Sigma_{\star}\Sigma_{\rm gas}
    }{
    \mu_{\rm e}m_{\rm p}v_{\rm rel}^{2}
    }.
    \label{eq:necrit}
\end{equation}

The relative velocity of NGC~3281 through the ICM is the main
uncertainty in the ram-pressure estimate. We therefore evaluate the
critical density over a velocity range. As a lower characteristic
velocity scale, we use the Antlia velocity dispersion,
\(v_{\rm rel}=\sigma_{\rm cl}=656~{\rm km\,s}^{-1}\). As an approximate
upper three-dimensional velocity scale, we use
\(v_{\rm rel}=\sqrt{3}\sigma_{\rm cl}=1136~{\rm km\,s}^{-1}\),
corresponding to the expectation for an isotropic velocity distribution.
This upper value should be interpreted as a characteristic
three-dimensional velocity scale, not as a directly measured orbital
velocity for NGC~3281.

For these two velocity assumptions, Eq.~\ref{eq:necrit} gives

\begin{align}
    n_{\rm e,crit}(\sigma_{\rm cl})
    &=
    1.1\times10^{-3}~
    {\rm cm}^{-3},
    \\
    n_{\rm e,crit}(\sqrt{3}\sigma_{\rm cl})
    &=
    3.6\times10^{-4}~
    {\rm cm}^{-3}.
\end{align}

We compare these values with the radially averaged Antlia ICM
electron-density profile from \citet{Wong2016}. We digitized the
published profile and interpolated it in logarithmic space to obtain a
continuous \(n_{\rm e}(R)\) relation. The intersections between this
profile and the two critical densities define the clustercentric radii
inside which the ICM would be dense enough for ram pressure to overcome
the gravitational restoring pressure at the present \ion{H}{i} edge
of NGC~3281.

\begin{figure*}[t!]
    \centering

    \begin{subfigure}[t]{0.48\textwidth}
        \centering
        \includegraphics[width=\linewidth]
        {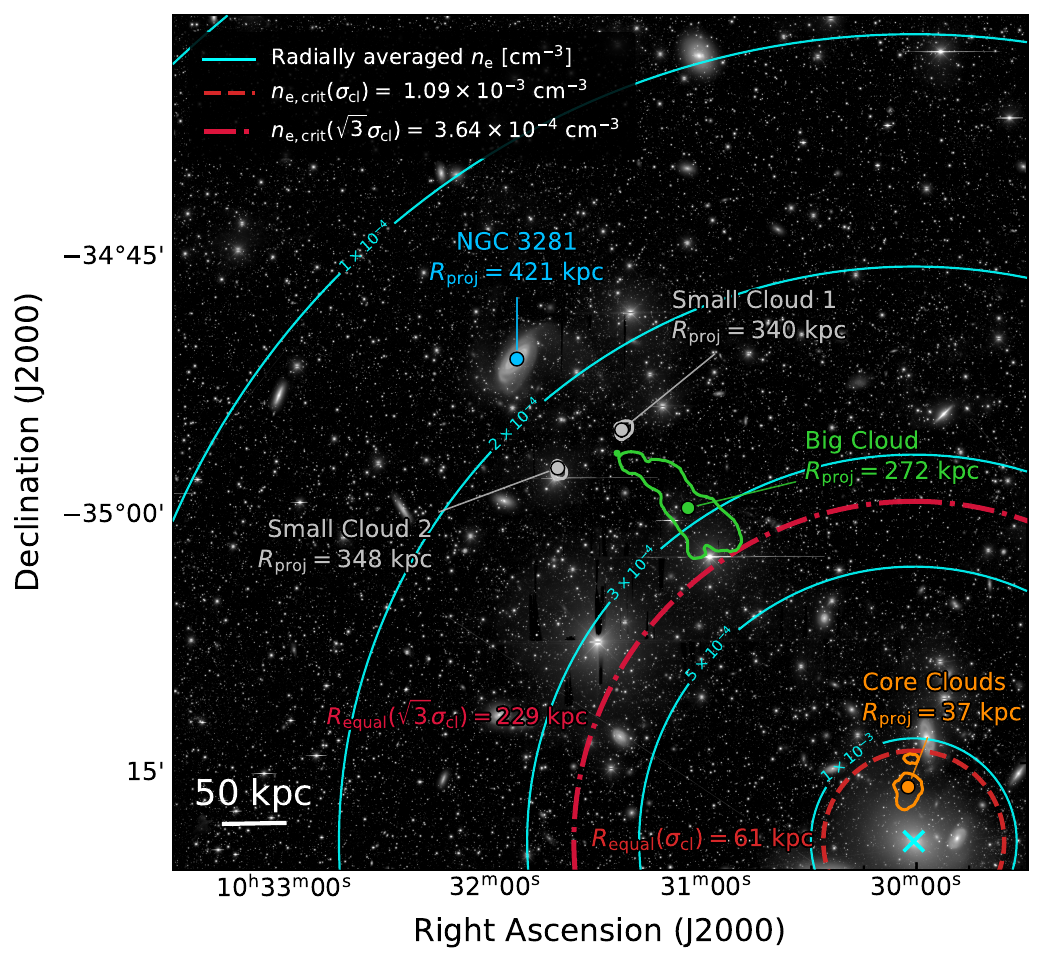}
        \caption{}
        \label{fig:DensityProfile_map}
    \end{subfigure}
    \hfill
    \begin{subfigure}[t]{0.48\textwidth}
        \centering
        \includegraphics[width=\linewidth]
        {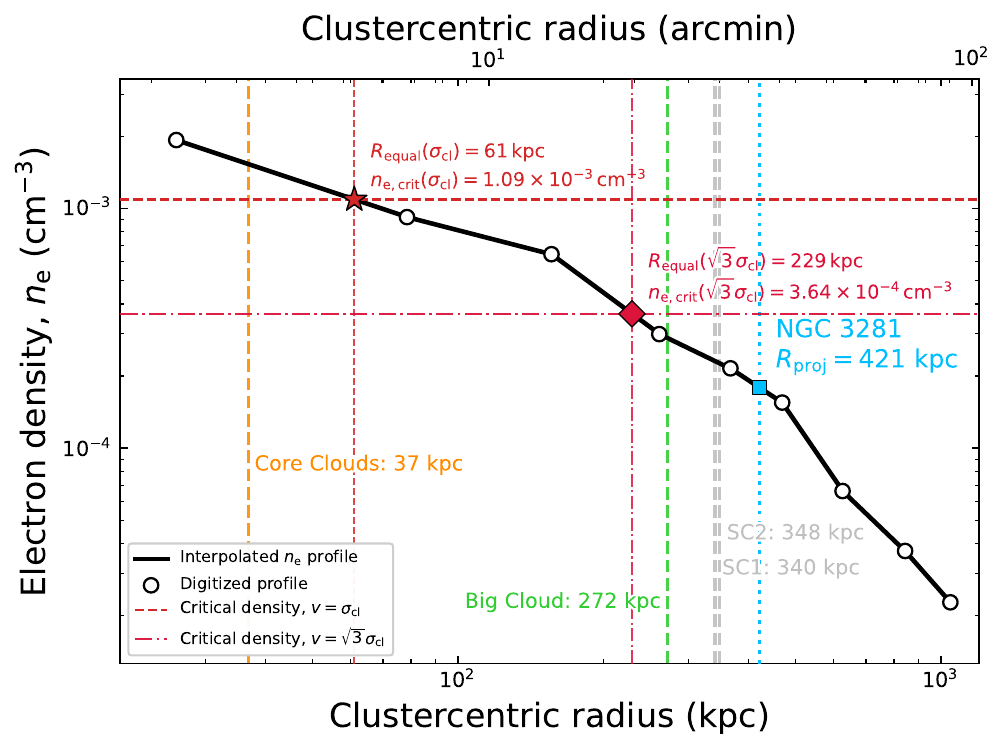}
        \caption{}
        \label{fig:DensityProfile_profile}
    \end{subfigure}

    \caption{
    Left: Optical image (r-band) of the Antlia cluster core overlaid with the projected \ion{H}{i} distribution around NGC~3281 and contours of the radially averaged ICM electron density. The cyan contours are
    obtained by projecting the radial electron-density profile shown in
    the right panel, and the cyan cross marks the adopted Antlia cluster
    center. The red dashed and dash-dotted circles mark the projected clustercentric radii at which the ICM electron density reaches the
    critical value required for ram pressure to overcome the
    gravitational restoring pressure at the observed \ion{H}{i} edge
    of NGC~3281, assuming \(v_{\rm rel}=\sigma_{\rm cl}\) and
    \(v_{\rm rel}=\sqrt{3}\sigma_{\rm cl}\), respectively.
    Right: Radial ICM electron-density profile of the Antlia cluster.
    The open circles show the profile digitized from \citet{Wong2016},
    and the black curve shows our interpolation of those data. The
    horizontal red dashed and dash-dotted lines show the critical
    electron densities, \(n_{\rm e,crit}\), for
    \(v_{\rm rel}=\sigma_{\rm cl}\) and
    \(v_{\rm rel}=\sqrt{3}\sigma_{\rm cl}\), respectively. Their
    intersections with the interpolated ICM profile define
    \(R_{\rm equal}(\sigma_{\rm cl})\) and
    \(R_{\rm equal}(\sqrt{3}\sigma_{\rm cl})\), the radii within which
    \(P_{\rm ram}\geq P_{\rm grav}\) for each assumed velocity.
    Vertical dashed lines mark the projected clustercentric radii of
    NGC~3281 and the associated \ion{H}{i} clouds.
    }
    \label{fig:DensityProfile}
\end{figure*}

We find \(R_{\rm equal}(\sigma_{\rm cl})\simeq61\) kpc and
\(R_{\rm equal}(\sqrt{3}\sigma_{\rm cl})\simeq229\) kpc. These radii
are shown in Fig.~\ref{fig:DensityProfile}. In the left panel, the
dashed and dash-dotted red circles show the projected clustercentric
radii where the radially averaged ICM reaches \(n_{\rm e,crit}\) for
\(v_{\rm rel}=\sigma_{\rm cl}\) and
\(v_{\rm rel}=\sqrt{3}\sigma_{\rm cl}\), respectively. In the right
panel, the same limits are shown as horizontal critical-density lines,
whose intersections with the interpolated ICM profile define
\(R_{\rm equal}\).

Thus, under the assumption of a smooth, radially averaged ICM profile,
the observed \ion{H}{i} truncation of NGC~3281 would be expected to
occur within a clustercentric radius of approximately \(61\)--\(229\) kpc,
depending on the adopted velocity. This range therefore provides an
estimate of the region in Antlia where ram pressure could have truncated
the gas disk down to the present observed \ion{H}{i} edge.

NGC~3281 is currently observed at a projected clustercentric radius of
\(R_{\rm proj}\simeq420\) kpc, outside the region where RPS would be
expected to truncate the disk to the observed \ion{H}{i} radius. The
detached \ion{H}{i} material is also observed at projected
clustercentric radii larger than, or at most comparable to, the outer
edge of this truncation region. This geometry suggests that the
\ion{H}{i} disk was truncated when NGC~3281 was closer to the
cluster center than it is today. The system is therefore consistent
with a post-pericentric scenario in which NGC~3281 passed through
denser inner ICM and has since moved outward, with stripped gas now
observed in its surroundings. The exact radius at which the disk was
truncated remains uncertain because it depends on the unknown
three-dimensional orbit, the true relative velocity through the ICM,
and possible local deviations from the adopted radially averaged ICM
density profile.

\subsection{Feeding of the AGN}
One of the most remarkable features of NGC~3281 is the strong \ion{H}{i} absorption at its center, the only \ion{H}{i} absorption detection in the Antlia cluster. Even more striking is that the absorption has a redshifted component (by $\sim 126$ km/s), which is less common than blueshifted \ion{H}{i} absorption \citep{Morganti2018}. As shown in the bottom left panel of Fig.~\ref{fig:ngc3281_multipanel}, the absorption profile is composed of three main components. The first two components resemble a broad double-peaked structure, which may arise from circumnuclear rotation \citep{Morganti2008}. However, the third component appears as an additional highly redshifted feature. Because redshifted absorption can trace gas moving toward the nucleus along the line of sight \citep[e.g.][]{Struve&Conway2012,Maccagni2017,Dutta2022}, this additional component is consistent with ongoing inflow that may contribute to the feeding of the SMBH and ultimately power the AGN outflows observed in the radio continuum. Independent evidence for ongoing nuclear fueling in NGC~3281 is provided by its X-ray variability, with NGC~3281 reported to be among the most variable sources in the best-observed subset of Seyfert~2 galaxies (\citealt{Boorman2024}; P.~Boorman, priv.~comm.).

To interpret the observed morphology of the radio continuum outflows, we place them in the context of the multi-phase outflow geometry reported in previous works. \cite{Storchi-Bergmann1992} proposed two possible biconical configurations for NGC~3281, with outflow axis inclinations of approximately $64^\circ$ and $109^\circ$ with respect to the line of sight. ALMA observations of the molecular gas in \citetalias{NGC3281_ALMA_2023} favor the latter configuration, in which the outflow axis is tilted by $\sim20^\circ$ from the disk normal. In such a configuration, propagation through a dense and clumpy ISM can promote asymmetric, bubble-like radio structures and provide favorable conditions for the entrainment or survival of cold gas, as shown by numerical simulations of low-power AGN jets interacting with a clumpy ISM \citep{Tanner2022}.

Within this framework, the radio continuum morphology of NGC~3281 is consistent with a tilted outflow whose large-scale appearance is influenced by interaction with the surrounding ISM. This would explain the asymmetric and distorted structures observed at low surface brightness. The higher surface-brightness radio emission, however, appears more symmetric, and the overall emission is roughly perpendicular to the galaxy disk, highlighting that the radio continuum does not necessarily trace the same outflow geometry as the molecular gas. This is not necessarily contradictory, since a similar transition from an inclined launch to an apparently perpendicular large-scale morphology is seen in simulations of jet-disk interactions \citep[see Figs.~14--15]{Mukherjee2018b}.

Given the projected extent of the radio continuum outflows, we can give a rough estimate of the characteristic outflow expansion timescale associated with the current radio structure by adopting a representative expansion velocity. For expansion speeds of $v_{\rm out}\sim200$--$500$~km~s$^{-1}$, consistent with bulk velocities measured for entrained gas in jet--ISM interaction systems \citep{MullerSanchez2011,Hardcastle2012} and with expectations from simulations of frustrated, pressure-driven outflows \citep{Mukherjee2018,Mukherjee2018b}, the observed radio extent of $\sim10$~kpc implies an outflow expansion timescale of $t_{\rm out}\sim20$--$50$~Myr.

We note that some of the low-level radio continuum features may be affected by background sources. In particular, the extended feature to the south-east shows a bump in surface brightness at a considerable distance from the main outflow, while the southernmost disconnected emission peak also appears to coincide with an optical blob.

Given the evidence that NGC~3281 has experienced both a past gravitational interaction and RPS, it is natural to consider whether these environmental processes contributed to its present nuclear activity. In simulations by \cite{King2015}, gravitational interactions can lower the angular momentum of \ion{H}{i} clouds via tidal stress and cloud-cloud collision, facilitating inflow. Multiple works have tried to link environmental effects to the onset of nuclear activity in galaxies, with mixed conclusions \citep[e.g.][]{Haines2012,vonderLinden2010,Poggianti2017,Peluso2022,Ricarte2020,Tiwari2025}. NGC~3281 therefore provides a remarkable nearby example in which this connection can be studied in detail.
 
The characteristic outflow expansion timescale inferred for the current radio continuum structure is significantly shorter than the timescale associated with the separation and survival of the Big \ion{H}{i} Cloud. As discussed in Section~\ref{disc_env}, the projected separation of the Big Cloud from NGC~3281 implies a characteristic timescale of $\sim300$~Myr, adopting the Antlia cluster velocity dispersion as a characteristic orbital velocity. This timescale is comparable to, but longer than, the galactic dynamical timescale of NGC~3281, \(t_{\rm dyn,gal}\sim200\)~Myr. We therefore favor a scenario in which the present AGN activity represents a delayed response to the environmental processes that reshaped the cold gas reservoir. If tidally perturbed or stripped gas requires of order a galactic dynamical time to lose angular momentum and migrate toward the central regions, then the current AGN activity could have been triggered after the main environmental perturbation, rather than simultaneously with it.

Another, complementary possibility is that NGC~3281 has undergone recurrent nuclear activity since the main stripping event, with the present radio continuum structure tracing the most recent episode. The relative timescales leave this possibility open, although they do not constrain the number or timing of any previous episodes.

In this delayed-AGN scenario, the radio outflow does not need to have acted on gas at the present projected distance of the Big \ion{H}{i} Cloud. If the AGN phase began after the main environmental perturbation, while NGC~3281 and the displaced gas were still closer together than they are today, AGN radiation and/or outflow-driven shocks could have contributed to ionizing or heating neutral gas between the galaxy and the stripped material. This could reduce the amount of detectable \ion{H}{i} in the region between NGC~3281 and the Big Cloud, thereby contributing to the apparent projected gap. In this picture, the gap would not necessarily trace only the original distribution of stripped gas, but could also reflect subsequent changes in the phase or ionization state of the gas.

While establishing a direct causal link between the environmental effects and the onset of the AGN activity is challenging, the consistency of the inferred timescales and physical properties provides compelling circumstantial evidence for such a connection. In particular, the presence of strongly redshifted \ion{H}{i} absorption together with the truncated \ion{H}{i} disk and the short timescale of the current radio outflow is naturally accommodated within a framework in which large-scale environmental processes have progressively redistributed and destabilized the cold gas reservoir over the past few hundred Myr. In this scenario, RPS and weak gravitational interactions likely helped create favorable conditions for delayed SMBH fueling, while the resulting AGN activity may also have contributed to changing the ionization state of gas in the inner surroundings of NGC~3281.

\section{Summary and conclusions}

In this work, we present an environmental view of the galaxy NGC~3281 in the Antlia cluster. Using new deep MeerKAT \ion{H}{i} and radio continuum observations, complemented by new deep optical DECam imaging, we examine the neutral gas distribution and radio outflows of the galaxy, together with the \ion{H}{i} content of its surrounding environment.

We find that NGC~3281 hosts a truncated \ion{H}{i} disk and is missing approximately $\sim81^{+12}_{-28}\%$ of its expected \ion{H}{i} mass. Compelling evidence indicates that part of this material has been displaced from the galaxy and now resides in a prominent, fully detached \ion{H}{i} structure (the Big Cloud), together with two smaller nearby \ion{H}{i} clouds, which together account for approximately $\sim18^{+26}_{-10}\%$ of the inferred missing \ion{H}{i}. All detected \ion{H}{i} debris is located on the south-west side of the galaxy, toward the Antlia cluster center. A zoomed DECam rgu view of the Big Cloud reveals a faint optical feature projected near the \ion{H}{i} peak, although its physical association with the \ion{H}{i} gas remains uncertain; if associated, it may trace localized in-situ star formation or stellar debris within the stripped material.

The truncated \ion{H}{i} disk, the strongly one-sided distribution of \ion{H}{i} debris, and the extended morphology of the Big Cloud all point toward RPS as the dominant mechanism shaping the observed \ion{H}{i} distribution. Our ram-pressure analysis further suggests that truncating the disk to its present \ion{H}{i} radius likely required NGC~3281 to have been closer to the cluster center than it is today, consistent with a post-pericentric scenario in which the galaxy has passed through denser inner ICM and is now observed farther out. However, the complete detachment of the Big Cloud, together with its kinematical imprint of the galaxy rotation, suggests that RPS alone is insufficient. This interpretation is further supported by deep optical imaging from DECam, which reveals faint stellar features around NGC~3281 indicative of a past weak gravitational interaction, likely contributing to the loosening of the gas reservoir prior to or during stripping.

Based on its projected separation, spatial extent, and kinematic properties, the Big \ion{H}{i} Cloud likely became detached from the galaxy $\sim300$~Myr ago, placing a lower limit on the survival time of neutral gas in the ICM. In addition, the presence of \ion{H}{i} clouds near the Antlia cluster core at a similar redshift to NGC~3281 suggests that stripping-related material may persist even longer, potentially extending this limit to $\sim600$~Myr, although the physical association of these Core Clouds with NGC~3281 remains speculative.

NGC~3281 exhibits strong redshifted \ion{H}{i} absorption against the nuclear radio continuum, providing direct evidence for ongoing inflow of cold gas toward the nucleus and naturally linking the environmentally processed gas reservoir with the current phase of SMBH fueling.

As a result of the ongoing nuclear fueling, the radio continuum emission of NGC~3281 reveals kpc-scale bipolar outflows emerging from the nuclear region. At high surface brightness, the emission appears relatively symmetric and perpendicular to the galaxy disk, while lower surface-brightness structures are more asymmetric. This morphology is consistent with interaction between the outflowing material and a dense, clumpy ISM.

Compared to the timescale associated with the environmental processes affecting NGC~3281, the inferred expansion timescale of the radio continuum structure is much shorter. Adopting representative expansion velocities from the literature, we estimate an outflow expansion timescale of only $\sim20$--50~Myr for the present outflow. This difference in timescales suggests that the present AGN activity may represent a delayed response to the environmental processes that reshaped the cold gas reservoir, with gas requiring of order a galactic dynamical time to lose angular momentum and migrate toward the nucleus. Nevertheless, multiple episodes of nuclear activity since the main stripping event cannot be ruled out.

NGC~3281 represents a rare nearby example in which the interplay between environmental processes and AGN activity can be studied in exceptional detail. This work provides the first characterization of the environmental effects acting on NGC~3281, based on the deepest and highest resolution \ion{H}{i} and radio continuum data available for this system to date. Together, these results highlight how large-scale environmental processes can precondition the cold gas reservoir of cluster galaxies over hundreds of Myr, potentially creating favorable conditions for delayed or recurrent SMBH fueling.

Future work will be crucial to further test and refine this picture. Improved constraints on the thermodynamic state of the Antlia ICM around NGC~3281, such as spatially resolved density and pressure profiles from X-ray observations \citep[e.g.][]{Srivastava2025}, would allow the ram-pressure history of the galaxy to be assessed more directly along its possible orbit. Tailored hydrodynamical modeling would also allow for a more quantitative assessment of whether RPS can reproduce the observed \ion{H}{i} truncation, the large projected separation of the Big Cloud, and the retained kinematic imprint of the galaxy rotation, or whether an additional weak gravitational interaction is required. Such modeling could also help clarify whether the observed AGN activity can arise naturally from environmentally driven gas redistribution. Finally, the data obtained for this work will be used to characterize the \ion{H}{i} content of the Antlia cluster as a whole, allowing NGC~3281 to be placed in a broader environmental context. In particular, its location in phase space and its properties relative to other environmentally affected galaxies in Antlia will provide further insight into its evolutionary history.

\begin{acknowledgements}
We thank Nushkia Chamba and Mireia Montes for carefully inspecting the DECam imaging and drawing our attention to the faint optical feature projected near the \ion{H}{i} peak of the Big Cloud. This research was supported by the Zhejiang Provincial Natural Science Foundation of China (Grant No. LY24A030001) and the Leading Innovation and Entrepreneurship Team of Zhejiang Province of China (Grant No. 2023R01008). J.B. acknowledges support from the Korean government through the Korea AeroSpace Administration (KASA; Grant No. RS-2026-25587698). V.O. acknowledges support from the DICYT--ESO Chile Comité Mixto under project PS 1757, Fondecyt Regular project No. 1251702, and the CIRAS-AI Project, code FIUF137139-USACH. M.S. acknowledges support from the NSF grant 2407821. The MeerKAT telescope is operated by the South African Radio Astronomy Observatory, which is a facility of the National Research Foundation, an agency of the Department of Science and Innovation. We acknowledge the use of the ilifu cloud computing facility (\url{https://www.ilifu.ac.za}), a partnership between the University of Cape Town, the University of the Western Cape, Stellenbosch University, Sol Plaatje University and the Cape Peninsula University of Technology. The ilifu facility is supported by contributions from the Inter-University Institute for Data Intensive Astronomy (IDIA, a partnership between the University of Cape Town, the University of Pretoria and the University of the Western Cape), the Computational Biology division at UCT and the Data Intensive Research Initiative of South Africa (DIRISA). The MeerKAT data published here have been reduced using the \texttt{CARACal} pipeline, partially supported by ERC Starting Grant No. 679627, ``FORNAX'', MAECI Grant No. ZA18GR02, DST-NRF Grant No. 113121 as part of the ISARP Joint Research Scheme, and BMBF project 05A17PC2 for D-MeerKAT \citep{Jozsa2020}. Information about \texttt{CARACal} is available at \url{https://caracal.readthedocs.io}.
\end{acknowledgements}

\bibliographystyle{aa}
\bibliography{refs}

\begin{appendix}
\nolinenumbers

\section{Generalized Least Squares Combination of \ion{H}{i} Mass Estimates}
\label{app:gls_combination}

In Section~\ref{sec:NGC3281_hi_mass_budget} we estimate the expected \ion{H}{i} mass of an unperturbed NGC~3281 using two scaling relations that trace different global galaxy properties: (i) using the optical size $D_{25}$ \citep{Boselli&Gavazzi2009}, and (ii) the stellar mass $M_{*}$ \citep{Parkash2018}. Each relation provides an estimate of $\log_{10} M_{\mathrm{H\,I,exp}}$ with an associated uncertainty expressed in dex. Because $D_{25}$ and $M_{*}$ trace related galaxy structure, these two estimates are not strictly independent. We therefore combine them using a generalized least squares average in logarithmic space, allowing for covariance between the predictors.

We define the vector of logarithmic expected \ion{H}{i} masses
\begin{equation}
\boldsymbol{\mu} =
\begin{pmatrix}
\mu_{1}\\
\mu_{2}
\end{pmatrix}
=
\begin{pmatrix}
\log_{10} M_{\mathrm{H\,I,exp}}^{(D_{25})}\\
\log_{10} M_{\mathrm{H\,I,exp}}^{(M_{*})}
\end{pmatrix},
\end{equation}
with corresponding uncertainties
\begin{equation}
\boldsymbol{\sigma} =
\begin{pmatrix}
\sigma_{1}\\
\sigma_{2}
\end{pmatrix}.
\end{equation}
We construct the covariance matrix
\begin{equation}
\mathbf{\Sigma} =
\begin{pmatrix}
\sigma_{1}^{2} & \rho\,\sigma_{1}\sigma_{2}\\
\rho\,\sigma_{1}\sigma_{2} & \sigma_{2}^{2}
\end{pmatrix},
\end{equation}
and adopt a correlation coefficient of $\rho = 0.5$.

The generalized least squares estimator for the combined expected \ion{H}{i} mass is
\begin{equation}
\mu_{\mathrm{GLS}} =
\frac{\mathbf{1}^{\mathsf{T}}\mathbf{\Sigma}^{-1}\boldsymbol{\mu}}
{\mathbf{1}^{\mathsf{T}}\mathbf{\Sigma}^{-1}\mathbf{1}},
\end{equation}
where $\mathbf{1} = (1,1)^{\mathsf{T}}$, with variance
\begin{equation}
\sigma_{\mathrm{GLS}}^{2} =
\left(\mathbf{1}^{\mathsf{T}}\mathbf{\Sigma}^{-1}\mathbf{1}\right)^{-1}.
\end{equation}
The combined expected \ion{H}{i} mass is then given by
\begin{equation}
\log_{10} M_{\mathrm{H\,I,exp}} = \mu_{\mathrm{GLS}} \pm \sigma_{\mathrm{GLS}}.
\end{equation}

\section{WISE W1 estimate of the stellar surface density}
\label{app:stellar_surface_density}

In Section~\ref{sec:RPS_analysis}, we estimate the stellar restoring force of
NGC~3281 from the local stellar surface density at the observed
\ion{H}{i} edge, measured using WISE W1 imaging from the AllWISE Atlas
products \citep{Cutri2021} of the Wide-field Infrared Survey Explorer
\citep[WISE;][]{Wright2010}, as described below.

We measured the local W1 surface brightness using two rectangular apertures placed along the galaxy major axis, one on each side of the galaxy. The apertures were centered at the locations where the major axis intersects the \(N_{\mathrm{H\,I}}=1.25\times10^{20}~{\rm cm}^{-2}\) \ion{H}{i} contour. This is the same column-density level used to define the \ion{H}{i} diameter, \(D_{\mathrm{H\,I}}=16.9\) kpc (\(87.5''\)). By placing the apertures directly on the observed \ion{H}{i} contour, the measurement follows the asymmetry of the \ion{H}{i} distribution rather than assuming a symmetric radius.

Each aperture has an angular size of \(8.5''\times8.5''\), corresponding to approximately \(1.64\times1.64\) kpc at the adopted distance. This size is comparable to the angular resolution of the WISE W1 image. Before measuring the aperture fluxes, a constant local background level was estimated as the median value in a 20-pixel-wide border around the WISE cutout and subtracted from the image.

For each aperture, we measured the total background-subtracted W1 signal,

\begin{equation}
    I_{{\rm DN},i}
    =
    \sum_{j \in i}
    \left(
    I_{{\rm DN},j}
    -
    I_{{\rm DN},{\rm bkg}}
    \right),
\end{equation}

where \(i\) denotes one of the two apertures and the sum is over all WISE pixels \(j\) inside that aperture.

The total W1 signal in each aperture was converted to a Vega magnitude
following the WISE image calibration,

\begin{equation}
    m_{{\rm W1},i}
    =
    {\rm MAGZP}
    -
    2.5\log_{10}\left(I_{{\rm DN},i}\right),
\end{equation}

where \({\rm MAGZP}\) is the W1 photometric zero point from the FITS header.
The corresponding W1 flux density was then computed from the WISE Vega flux
calibration as

\begin{equation}
    F_{\nu,{\rm W1},i}
    =
    F_{\nu,0}^{\rm W1}
    10^{-0.4m_{{\rm W1},i}},
\end{equation}

where \(F_{\nu,0}^{\rm W1}=306.682\) Jy is the adopted W1 zero-magnitude flux
density.

The W1 luminosity density in each aperture was then computed as

\begin{equation}
    L_{\nu,{\rm W1},i}
    =
    4\pi D^{2}F_{\nu,{\rm W1},i}.
\end{equation}

To express this luminosity in solar units, we used the corresponding solar W1
luminosity density,

\begin{equation}
    L_{\nu,\odot,{\rm W1}}
    =
    4\pi(10~{\rm pc})^{2}
    F_{\nu,0}^{\rm W1}
    10^{-0.4M_{\odot,{\rm W1}}},
\end{equation}

with \(M_{\odot,{\rm W1}}=3.24\) mag \citep{Cluver2014}. The W1 luminosity
surface density in each aperture was then obtained by dividing the aperture
luminosity, in solar units, by the physical area of the aperture,

\begin{equation}
    \Sigma_{L,{\rm W1},i}
    =
    \frac{L_{\nu,{\rm W1},i}/L_{\nu,\odot,{\rm W1}}}
    {A_i},
\end{equation}

where \(A_i\) is the physical area subtended by the WISE pixels inside
aperture \(i\). This gives \(\Sigma_{L,{\rm W1}}\) in units of
\(L_{\odot}\,{\rm pc}^{-2}\).

Finally, we converted the W1 luminosity surface density into stellar surface
density using

\begin{equation}
    \Sigma_{\star,i}
    =
    \Upsilon_{\rm W1}
    \Sigma_{L,{\rm W1},i}.
\end{equation}

We adopted a fixed W1 stellar mass-to-light ratio of
\(\Upsilon_{\rm W1}=0.70~M_{\odot}/L_{\odot}\), following the W1 mass-to-light
calibration of \citet{Cluver2014}.

The stellar surface density used in the restoring-force calculation is the
arithmetic mean of the two aperture measurements,

\begin{equation}
    \Sigma_{\star}
    =
    \frac{1}{2}
    \left(
    \Sigma_{\star,+}
    +
    \Sigma_{\star,-}
    \right).
\end{equation}

Using the two \ion{H}{i}-edge apertures, we obtain

\begin{equation}
    \Sigma_{L,{\rm W1}}
    \simeq
    5.3\times10^{2}~
    L_{\odot}\,{\rm pc}^{-2},
\end{equation}

and therefore

\begin{equation}
    \Sigma_{\star}
    \simeq
    3.7\times10^{2}~
    M_{\odot}\,{\rm pc}^{-2}.
\end{equation}

\end{appendix}

\end{document}